\documentclass[11pt]{article}

\usepackage[T1]{fontenc}
\usepackage[utf8]{inputenc}
\usepackage{lmodern}
\usepackage[margin=1in]{geometry}
\usepackage{amsmath,amssymb,amsthm,mathtools}
\usepackage{booktabs,tabularx,array}
\usepackage{enumitem}
\usepackage{microtype}
\usepackage{xcolor}
\usepackage[colorlinks=true,linkcolor=blue!55!black,citecolor=green!35!black,urlcolor=blue!55!black]{hyperref}

\newtheorem{theorem}{Theorem}[section]
\newtheorem{lemma}[theorem]{Lemma}
\newtheorem{proposition}[theorem]{Proposition}
\newtheorem{corollary}[theorem]{Corollary}
\newtheorem{hypothesis}[theorem]{Hypothesis}
\theoremstyle{definition}
\newtheorem{definition}[theorem]{Definition}
\newtheorem{remark}[theorem]{Remark}

\newcommand{\poly}{\mathrm{poly}}
\newcommand{\NP}{\mathsf{NP}}
\newcommand{\PP}{\mathsf{P}}
\newcommand{\coNPpoly}{\mathsf{coNP}/\mathsf{poly}}
\newcommand{\F}{\mathbb{F}}
\newcommand{\eps}{\varepsilon}
\newcommand{\HSAT}{\mathcal{H}_{\mathrm{SAT}}}
\newcommand{\HHP}{\mathcal{H}_{\mathrm{HP}}}
\newcommand{\cS}{c_S}
\newcommand{\cH}{c_H}
\newcommand{\eHP}{e_{\mathrm{HP}}}
\newcommand{\eDHP}{e^{\rightarrow}_{\mathrm{HP}}}
\newcommand{\NAE}{\mathrm{NAE}}
\newcommand{\im}{\operatorname{im}}
\newcommand{\E}{\mathbb{E}}
\DeclarePairedDelimiter{\ceil}{\lceil}{\rceil}
\DeclarePairedDelimiter{\floor}{\lfloor}{\rfloor}
\DeclarePairedDelimiter{\abs}{\lvert}{\rvert}

\setlist[enumerate]{topsep=4pt,itemsep=2pt}
\setlist[itemize]{topsep=4pt,itemsep=2pt}

\title{Unpredictability in Fine-Grained Complexity:\\
The Linear and Quasilinear Witness Hypotheses}
\author{Divesh Aggarwal\\
National University of Singapore\\
\texttt{divesh@comp.nus.edu.sg}}
\date{December 2026}

\begin{document}
\maketitle

\begin{abstract}
The Exponential Time Hypothesis (ETH) was recently refuted: 3SAT on $n$ variables can be solved in time $2^{o(n)}$. The new algorithms count satisfying assignments but do not seem to help find one in polynomial time with probability $2^{-o(n)}$. We propose to base fine-grained lower bounds on this success probability, or equivalently on how much witnesses can be compressed. The Linear Witness Hypothesis (LWH), proposed concurrently by Kamath, Kumar, and Manurangsi, states that for some $c>0$, no polynomial-time algorithm finds a satisfying assignment of every satisfiable 3-CNF formula on $n$ variables with probability $2^{-cn}$. We show that LWH survives sparsification with an arbitrarily small loss in $c$, which the usual argument cannot give for running-time hypotheses consistent with the new algorithms. Hence ETH lower bounds proved by sparsification and a linear-size witness-preserving reduction, such as those for Independent Set and Hamiltonian Path, become lower bounds on the success probability under LWH. Gap reductions are more delicate, but we show that the dot-product proofs of Bitansky et al. can be decoded, so under LWH no polynomial-time algorithm approximates the Nearest Codeword Problem on codes of length $N$ within some constant factor with success probability $2^{-o(N)}$.

  The Quasilinear Witness Hypothesis (QLWH) is the analogous statement for Hamiltonian Path on $n$ vertices, with $2^{-cn\log n}$ in place of $2^{-cn}$. We show that QLWH is equivalent to the corresponding hypothesis for a task that looks much easier: given a directed graph on $n$ vertices, output $n$ ordered pairs of vertices, $n/\log_2 n$ of which are distinct arcs of one Hamiltonian path. Under QLWH, a polynomial-time reduction that sparsifies Hamiltonian Path, or maps it to 3SAT with $o(n\log n)$ variables, can preserve a witness only with probability $2^{-\Omega(n\log n)}$.
\end{abstract}

\section{Introduction}\label{sec:intro}

The Exponential Time Hypothesis (ETH) of Impagliazzo and Paturi~\cite{IP01}
asserts that there is a constant $\delta>0$ such that \textsf{3SAT} on $n$
variables cannot be solved in time $2^{\delta n}$, and its strong form
SETH~\cite{IP01,CIP09} asserts that for every $\eps>0$ there is a $k$ such
that $k$-SAT cannot be solved in time $2^{(1-\eps)n}$. Together with the
sparsification lemma~\cite{IPZ01}, these two hypotheses are behind a large
part of the tight lower bounds in fine-grained complexity: for exact and
parameterized algorithms~\cite{CHKX06,LMS11,CDLMNOPSW16}, for
approximation~\cite{Dinur16,ManurangsiRaghavendra17,BHIRW26}, for problems on
codes and lattices~\cite{BGS17,SV19,ABGS21}, and for problems in
$\PP$~\cite{Williams05,Vassilevska18}. We refer to the
books~\cite{CFKLMPPS15,DGH26} for many more examples.

In October 2026 both hypotheses were refuted. Two preprints, one by
OpenAI~\cite{OpenAI26} and one credited to Claude~\cite{Claude26}, give
deterministic algorithms that count the satisfying assignments of a $k$-CNF
formula on $n$ variables in time $2^{O_k(n\log\log n/\sqrt{\log n})}$, and
Mazor and Pass~\cite{MazorPass26} then gave an elementary proof that
\textsf{3SAT} can be solved in time $2^{o(n)}$.\footnote{Both preprints come
with proofs formalized in Lean; see~\cite{IPW26} for a discussion. None of our
results depends on these algorithms. We use them only when we discuss the
running time of \textsf{3SAT}.}

One way forward is to keep the reductions and weaken the hypothesis, for
instance to the assumption that \textsf{3SAT} cannot be solved in time
$2^{n^{1-\eps}}$ for any $\eps>0$. This assumption is known as Weak ETH, or as
Almost-ETH~\cite{Manurangsi26}, and Brunner et al.~\cite{MITHardness26}
showed that it is equivalent to the Satisfiability Hypothesis of Stearns and
Hunt~\cite{StearnsHunt90}. The trouble is the sparsification step, which is
part of almost every such lower bound. A typical proof first replaces the
given formula by $2^{\eps n}$ formulas with $O(n)$ clauses each, and then
applies a reduction of linear size to each of them. If \textsf{3SAT} requires
time $2^{\delta n}$, we can take $\eps<\delta$ and the first step is free. If
all we know is a lower bound of the form $2^{n/g(n)}$ with $g(n)\to\infty$,
then $\eps$ has to be at most $1/g(n)$. Since the density of the sparse
formulas grows polynomially in $1/\eps$~\cite{CIP06}, the resulting lower
bounds lose a superconstant factor in the exponent
(Remark~\ref{rem:runtime}). Such hypotheses are also close to the new upper
bounds. The 3SUM, APSP, $k$-Clique, and Hyperclique hypotheses were refuted at
about the same
time~\cite{AlmanVassilevska26,ALPPW26,Fischer26,VassilevskaZamir26}.

In this paper we measure hardness instead by the probability with which a
polynomial-time algorithm finds a satisfying assignment.

\subsection{Success probability and witness length}

Most algorithms for \textsf{3SAT} that were known before 2026 work by
repeating a randomized polynomial-time procedure. For example,
Sch\"oning's algorithm~\cite{Schoning99} starts from a uniformly random
assignment and repeats the following $3n$ times: if some clause is violated,
pick one of the variables of this clause at random and flip its value. If the
formula is satisfiable, this finds a satisfying assignment with probability
about $(3/4)^n$, and the procedure is repeated $(4/3)^n\,\poly(n)$ times.
Paturi and Pudl\'ak~\cite{PaturiPudlak10} call a probabilistic
polynomial-time algorithm with one-sided error, whose success probability may
be exponentially small, an \emph{OPP algorithm}. For us, an OPP algorithm
either outputs a witness or fails. The PPSZ algorithm~\cite{PPZ99,PPSZ05} is
of this form, and so are backtracking algorithms whose leaves are solved in
polynomial time~\cite{MonienSpeckenmeyer85}.

An OPP algorithm with success probability $2^{-h}$ is essentially the same
thing as a \emph{compressed witness} of length $h$, that is, a string of $h$
bits from which a polynomial-time algorithm can recover a witness after a
randomized polynomial-time preprocessing of the
instance~\cite{AggarwalMaurer11,DNS16}. We will informally call the smallest
such $h$ the \emph{witness length} of the problem; Aggarwal and
Maurer~\cite{AggarwalMaurer11} call it the unpredictability entropy. Trying all
compressed witnesses gives an algorithm with running time $2^h\,\poly(n)$, but
nothing is known in the other direction. We study the following two
hypotheses, which are stated formally in Section~\ref{sec:hypotheses}.

\begin{quote}
\textbf{Linear Witness Hypothesis (LWH).} For some constant $c>0$, the
satisfying assignments of 3-CNF formulas on $n$ variables cannot be compressed
to $cn$ bits.

\smallskip
\textbf{Quasilinear Witness Hypothesis (QLWH).} For some constant $c>0$, the
Hamiltonian paths of graphs on $n$ vertices cannot be compressed to
$c\,n\log_2 n$ bits.
\end{quote}

\noindent
Equivalently, no OPP algorithm finds a satisfying assignment with probability
$2^{-cn}$, and no OPP algorithm finds a Hamiltonian path with probability
$2^{-cn\log_2 n}$. An assignment has $n$ bits and an ordering of the vertices
has about $n\log_2 n$ bits, so the hypotheses say that these natural
witnesses cannot be compressed by more than a constant factor. LWH was
proposed concurrently by Kamath, Kumar, and Manurangsi~\cite{KKM26}, under
the name Exponential Probability Hypothesis; see Section~\ref{sec:related}.

LWH would follow from the randomized version of ETH, and the refutation of
ETH does not seem to affect it. The algorithms of~\cite{Claude26,OpenAI26}
are deterministic, and they compute the number of satisfying assignments as a
sum with cancellations whose terms do not correspond to assignments. We do not
see how to get from them, or from~\cite{MazorPass26}, an OPP algorithm with
success probability $2^{-o(n)}$. The best OPP algorithm for \textsf{3SAT} that
we know of is still PPSZ, which succeeds with probability at least
$2^{-0.387n}$~\cite{PPSZ05,Hertli14}.

Sparsification is the reason for asking for a linear exponent.
Calabro~\cite{Calabro09} showed that one of the $2^{\eps n}$ sparse formulas
can be sampled in polynomial time so that each of them appears with
probability at least $2^{-\eps n}$. For an OPP algorithm, sparsification
therefore costs a factor of $2^{-\eps n}$ in the success probability, and if
$\eps$ is a small constant, a positive constant is left in the exponent. A
lower bound under ETH that is proved by sparsification and a reduction of
linear size thus becomes a lower bound under LWH, provided that a witness for
the target instance can be mapped back to a witness for the source instance.
Where ETH said that the target problem has no algorithm with running time
$2^{o(K)}$ for its parameter $K$, LWH says that it has no compressed witnesses
of length $o(K)$.

This conclusion is weaker than a lower bound on the running time. It says
nothing about decision or counting, or about algorithms that do not consist of
repeating a polynomial-time algorithm, and many of the problems that we
consider can now be solved in time $2^{o(K)}$~\cite{Claude26,KPSXZ26}. It does
say that every OPP algorithm for the problem has to be repeated
$2^{\Omega(K)}$ times, and that a polynomial-time algorithm needs $\Omega(K)$
bits of help in order to find a solution. We also note that for the witness
length, the analogue of Weak ETH follows from a standard assumption: by a
theorem of Drucker~\cite{Drucker13}, unless $\NP\subseteq\coNPpoly$, no
polynomial-time algorithm finds a satisfying assignment of every satisfiable
3-CNF formula with probability $2^{-n^{1-\eps}}$
(Proposition~\ref{prop:drucker}). LWH asks for a linear exponent instead.

\paragraph{Hamiltonian Path.}
For Hamiltonian Path, the gap between the running time and the witness length
is much older. The problem can be solved in time $2^n\,\poly(n)$ by dynamic
programming~\cite{Bellman62,HeldKarp62} or by
inclusion--exclusion~\cite{Karp82}, and Bj\"orklund~\cite{Bjorklund14}
decides Hamiltonicity of undirected graphs in time $1.657^n$. None of these
algorithms is an OPP algorithm. Paturi and Pudl\'ak~\cite{PaturiPudlak10}
pointed out that no OPP algorithm for Hamiltonian Path was known whose success
probability is significantly better than $1/n!$, and asked whether OPP
algorithms can do as well as the best algorithms for this problem and for
$k$-colorability; see also~\cite{Paturi15slides,Nederlof16notes}. In a related
direction, Drucker, Nederlof, and Santhanam~\cite{DNS16} asked whether witness
compression to a linear number of bits can be ruled out for some problem that
has witness compression to a quasilinear number of bits.

Very recently, Ajaykrishnan~E~S, Lokshtanov, Saurabh, and Xue~\cite{ELSX26a}
and Koana, Kumabe, and Nederlof~\cite{KKN26} showed that Hamiltonicity of
directed graphs can be decided in time $2^{o(n)}$. Both algorithms first
sparsify the graph and then reduce the sparse graphs to the counting problems
that are solved in~\cite{Claude26,OpenAI26}. The sparsification step is
relevant to QLWH, because it preserves witnesses. In~\cite{ELSX26a}, the graph
is replaced by $2^{O(n/\log n)}$ spanning subgraphs of polylogarithmic maximum
outdegree, one of which has a Hamiltonian cycle if the graph has one. In a
graph of maximum outdegree $\Delta$, guessing a successor for every vertex
finds a Hamiltonian cycle with probability at least $\Delta^{-n}/2$, and so a
Hamiltonian cycle can be found in time $2^{O(n/\log n)}$ with probability
$2^{-O(n\log\log n)}$. This does not contradict QLWH, since the subgraphs are
not computed in polynomial time. Still, QLWH depends on the restriction to
polynomial time in a way that LWH, as far as we know, does not: for
\textsf{3SAT} we do not know of an algorithm with running time
$2^{O(n/\log n)}$ and success probability $2^{-o(n)}$. In fact, QLWH is
equivalent to the statement that no sparsification of this kind can be
computed in polynomial time, even with success probability $2^{-cn\log_2 n}$
for some $c>0$ (Remark~\ref{rem:subexp}). Table~\ref{tab:known} summarizes
the known bounds.

\begin{table}[htb]
\centering
\small
\renewcommand{\arraystretch}{1.25}
\begin{tabularx}{\textwidth}{@{}>{\raggedright\arraybackslash}p{2.4cm}
  >{\raggedright\arraybackslash}X
  >{\raggedright\arraybackslash}X
  >{\raggedright\arraybackslash}X@{}}
\toprule
Problem & Time exponent & Shortest compressed witness known &
Lower bound on witness length\\
\midrule
\textsf{3SAT}, $n$ variables &
$O(n\log\log n/\sqrt{\log n})$ \cite{Claude26,OpenAI26} &
$0.387n$ \cite{PPSZ05,Hertli14}, slightly less by \cite{Scheder24} &
$\cS n$ under LWH; $n^{1-\eps}$ if $\NP\not\subseteq\coNPpoly$
\cite{Drucker13}\\
Hamiltonian Path, $n$~vertices &
$O(n(\log\log n)^2/\sqrt{\log n})$ \cite{KKN26} &
$\tfrac12 n\log_2 n$ (Proposition~\ref{prop:hpbounds}) &
$\cH n\log_2 n$ under QLWH; $\Omega(n)$ under LWH\\
\bottomrule
\end{tabularx}
\caption{Time exponents and witness lengths. The time exponent is the
logarithm to base two of the running time. Witness lengths refer to decoders
that run in polynomial time; with decoders that run in time $2^{O(n/\log n)}$,
Hamiltonian Path has compressed witnesses of length $O(n\log\log n)$
(Remark~\ref{rem:subexp}).}
\label{tab:known}
\end{table}

\subsection{Our results}

\paragraph{The Linear Witness Hypothesis.}
To use LWH in place of ETH, a reduction has to do more than map yes-instances
to yes-instances. An algorithm that succeeds with probability $2^{-\Omega(n)}$
cannot be amplified inside a polynomial-time reduction, so from a single
solution of the target instance we must be able to compute a witness for the
source instance. We call reductions with this property
\emph{witness-preserving}. They may be randomized and they may fail, and the
probability that the reduction outputs an instance from which a witness can be
recovered is its \emph{retention}. If the retention is $\rho$ and an algorithm
for the target problem succeeds with probability $p$, then one call to this
algorithm solves the source instance with probability at least $\rho p$.
Since sparsification is a witness-preserving reduction with retention
$2^{-\eps n}$, LWH does not depend on the density of the formulas.

\begin{theorem}[see Theorem~\ref{thm:sparse}]\label{thm:intro-robust}
The following are equivalent.
\begin{enumerate}[label=\textup{(\roman*)}]
\item LWH.
\item For some constants $D$ and $c>0$, satisfying assignments of 3-CNF
formulas with $n$ variables, in which every variable occurs at most $D$
times, cannot be compressed to $cn$ bits.
\item For some constant $c>0$, satisfying assignments of CNF formulas with $n$
variables, of width at most three, in which every variable occurs at most
three times, cannot be compressed to $cn$ bits.
\end{enumerate}
Moreover, the constant in (ii) can be taken arbitrarily close to the constant
in (i).
\end{theorem}

More generally, every lower bound under ETH that is proved by sparsification
followed by a witness-preserving reduction of linear size carries over to LWH
(Theorem~\ref{thm:transfer}). The textbook reductions from \textsf{3SAT} are
of this kind, and so we obtain the following.

\begin{theorem}[see Corollary~\ref{cor:classical} and
Proposition~\ref{prop:hpbounds}]\label{thm:intro-classical}
Under LWH, no polynomial-time algorithm has success probability $2^{-o(K)}$
for Independent Set, Vertex Cover, or 3-Coloring on $K$ vertices, for Subset
Sum with $K$ items, or for Hamiltonian Path on $K$ vertices.
\end{theorem}

Except for Hamiltonian Path, these bounds are tight up to the constant in the
exponent, since a solution can be guessed.

Gap reductions are harder to transfer. A gap reduction only promises a gap
between the values of yes- and no-instances, and it need not come with a way
to turn an approximate solution of the target instance into a witness for the
source instance. Bitansky, Harsha, Ishai, Rothblum, and Wu~\cite{BHIRW26}
used their dot-product proofs to show that, under ETH, approximating the
Nearest Codeword Problem within some constant factor requires time
$2^{\Omega(n)}$. We show that their reduction can be decoded. Under LWH, this
gives constants $c>0$ and $\gamma>1$ such that, for codes of length $N$ with
constant rate and constant relative distance, no polynomial-time algorithm
finds with probability $2^{-cN}$ a codeword whose distance from a given target
is at most $\gamma$ times the minimum (Theorem~\ref{thm:ncp}). In the code
that we construct, a message consists of an assignment, the values of the
gates of a circuit that checks the assignment, and a proof string, and the
distance of a codeword from the target grows with the number of tests that its
message fails. Using the distance of the square of the underlying
algebraic-geometry code, we show that every message other than the intended
encoding of a satisfying assignment fails a constant fraction of the tests,
including a satisfying assignment that comes with a wrong proof string. Since
the gate values are determined by the assignment, each satisfying assignment
has exactly one intended encoding. Hence every codeword that is close enough
to the target encodes a satisfying assignment, and the assignment can be read
off from it. Kamath, Kumar, and Manurangsi~\cite{KKM26} assume a gap version
of their hypothesis separately. Theorem~\ref{thm:ncp} gives no such gap for
\textsf{3SAT}, but for the Nearest Codeword Problem it derives a constant gap
from LWH itself.

\paragraph{Hamiltonian Path and the Quasilinear Witness Hypothesis.}
We begin with a simple observation: there is an OPP algorithm for Hamiltonian
Path with success probability $2^{-\frac12 n\log_2 n}$. Guess the vertices at
the odd positions of the path. The remaining vertices can then be placed by
computing a perfect matching in a bipartite graph
(Proposition~\ref{prop:hpbounds}). This halves the exponent of the trivial
algorithm. We are not aware of an earlier reference for this observation.

Our main result on Hamiltonian Path says that finding a small part of a
Hamiltonian path costs as many bits per arc as finding all of it. Suppose that
a directed graph on $n$ vertices has a Hamiltonian path, and consider the task
of outputting a list of $n$ ordered pairs of vertices such that
$\floor{n/\log_2 n}$ distinct pairs in the list are arcs of one Hamiltonian
path. The algorithm does not have to know which pairs these are. To state the
result, define the \emph{rate} of a task at a scale $s(n)$ as the infimum of
all $d\ge 0$ such that some OPP algorithm succeeds with probability
$2^{-d\,s(n)}$ on all sufficiently large yes-instances. Let $\eDHP$ and $\eHP$
be the rates of finding a Hamiltonian path in directed and in undirected
graphs, respectively, at the scale $n\log_2 n$. QLWH is then the statement that
$\eHP>0$.

\begin{theorem}[see Theorem~\ref{thm:arcs} and Lemma~\ref{lem:directed}]
\label{thm:intro-arcs}
Let $1\le k(n)\le n-1$ and $n-1\le b(n)\le n^{1+o(1)}$, with
$\log(n/k(n))=o(\log n)$. At the scale $k(n)\log_2 n$, the rate of the
following task is exactly $\eDHP$: given a directed graph on $n$ vertices that
has a Hamiltonian path, output a list of at most $b(n)$ ordered pairs, at least
$k(n)$ distinct ones of which are arcs of one Hamiltonian path. Moreover,
$\eHP\le\eDHP\le 3\,\eHP$.
\end{theorem}

With $k(n)=\floor{n/\log_2 n}$ and $b(n)=n$, it follows that QLWH holds if and
only if for some $c'>0$ no OPP algorithm outputs, with probability
$2^{-c'n}$, a list of $n$ pairs that contains $\floor{n/\log_2 n}$ distinct
arcs of one Hamiltonian path. The proof of the theorem is not difficult. Given
an algorithm for the whole path, we guess the set of the first $k+1$ vertices
of a Hamiltonian path and find a Hamiltonian path in the subgraph that they
induce. In the other direction, we guess which $k$ of the pairs in the list
are correct, contract the paths that they form, and repeat. At the scale
$n\log n$ every arc of the path is worth $\log_2 n$ bits, whereas guessing a
set of vertices, or a subset of a list of $n^{1+o(1)}$ pairs, costs only
$o(\log n)$ bits per element.

In a graph $H$, guessing a successor for every vertex finds a Hamiltonian path
with probability at least $\frac12\prod_v(d_H(v)+1)^{-1}$, which is
$2^{-o(n\log n)}$ when $H$ has $O(n)$ vertices and $n^{1+o(1)}$ edges. Under
QLWH, a polynomial-time reduction that makes instances of Hamiltonian Path
sparse and preserves a witness must therefore have small retention.

\begin{theorem}[informal; see Theorem~\ref{thm:hpsparse} and
Corollary~\ref{cor:shortwitness}]\label{thm:intro-hpsparse}
Assume QLWH with constant $\cH$.
\begin{enumerate}[label=\textup{(\roman*)}]
\item A polynomial-time witness-preserving reduction from Hamiltonian Path on
$n$ vertices to graphs with $O(n)$ vertices and $n^{1+o(1)}$ edges has
retention at most $2^{-(\cH-o(1))n\log_2 n}$ for infinitely many $n$.
\item A polynomial-time witness-preserving reduction with retention
$2^{-o(n\log n)}$ from Hamiltonian Path on $n$ vertices to \textsf{3SAT}, to
circuit satisfiability, or to Independent Set produces, for infinitely many
$n$, instances with $\Omega(n\log n)$ variables or vertices.
\end{enumerate}
\end{theorem}

For \textsf{3SAT}, by contrast, sparsification has retention $2^{-\eps n}$ for
every $\eps>0$. By part~(i), the sparsification of~\cite{ELSX26a}, which has
$2^{O(n/\log n)}$ branches, cannot be carried out in polynomial time per
branch unless QLWH fails (Remark~\ref{rem:subexp}). Part~(ii) should be
compared with the classical reductions from \textsf{3SAT} to Hamiltonian Path,
which are witness-preserving and have linear size. Thus \textsf{3SAT} reduces
to Hamiltonian Path with a linear blow-up, whereas under QLWH a
witness-preserving reduction in the other direction with retention
$2^{-o(n\log n)}$ needs $\Omega(n\log n)$ variables.

\subsection{Related work}\label{sec:related}

Concurrently with this work, Kamath, Kumar, and Manurangsi proposed, in the
December 2026 revision of~\cite{KKM26}, the \emph{Exponential Probability
Hypothesis} (EPH): there is a constant $c_0>0$ such that no randomized
polynomial-time algorithm outputs a satisfying assignment of every satisfiable
$N$-variable 3-CNF formula with probability at least $2^{-c_0N}$. This is LWH,
in the form $\HSAT(c_0)$ in which we use it (Section~\ref{sec:hypotheses}).
Their motivation is the same as ours, namely the refutation of ETH and the
work on OPP algorithms~\cite{PaturiPudlak10,Drucker13,DNS16}, but the two
papers use the hypothesis differently. In~\cite{KKM26}, a gap version of EPH,
and a variant of it with randomized advice, are used to prove lower bounds for
differentially private approximation algorithms. Here we study how the
hypothesis behaves under sparsification, which reductions preserve it, and the
corresponding hypothesis for Hamiltonian Path.

OPP algorithms were introduced by Paturi and Pudl\'ak~\cite{PaturiPudlak10},
who related their success probability for circuit satisfiability to circuit
lower bounds through an amplification lemma, and asked the questions about
Hamiltonian Path and $k$-colorability mentioned above. Aggarwal and
Maurer~\cite{AggarwalMaurer11} showed that the unpredictability entropy of a
search problem, a notion that goes back to~\cite{HLR07}, is equal to its
leakage-resilience limit and to the length of its compressed witnesses.
Drucker, Nederlof, and Santhanam~\cite{DNS16} studied witness compression as a
model of branching algorithms and separated it, under a standard assumption,
from dynamic programming for several parameterized problems. The lower bound
for \textsf{3SAT} under $\NP\not\subseteq\coNPpoly$ is due to
Drucker~\cite{Drucker13}, and builds on the work on instance
compression~\cite{HarnikNaor10,FortnowSanthanam11,DellvanMelkebeek14}.
Unconditional lower bounds on the success probability are known for the PPSZ
algorithm~\cite{PST17,SchederTalebanfard20}.

Other replacements for ETH have been proposed. Brunner et
al.~\cite{MITHardness26} argue for the hypothesis of Stearns and
Hunt~\cite{StearnsHunt90}, and Szeider~\cite{Szeider26clique} proposes a
hypothesis about $k\times k$ Clique from which the $2^{\Omega(k\log k)}$ lower
bounds of Lokshtanov, Marx, and Saurabh~\cite{LMS18} follow. These are
hypotheses about the running time. Meanwhile, the new counting algorithms have
led to subexponential algorithms for further
problems~\cite{KPSXZ26,ELSX26a,KKN26,ELSX26b}.

Computing a witness from a part of it was studied
in~\cite{GHLP99,GRW02}, and finding a string that is close to a witness in
Hamming distance in~\cite{KumarSivakumar99,FLN00}. The measure in
Theorem~\ref{thm:intro-arcs} is different, since it counts the arcs of one
witness that appear in the output. Jansen and Pieterse~\cite{JansenPieterse15}
proved that instances of Hamiltonian Cycle cannot be compressed to
$O(n^{2-\eps})$ bits unless $\NP\subseteq\coNPpoly$, whereas
Theorem~\ref{thm:intro-hpsparse} concerns reductions that only have to
preserve a witness, and only with small probability. Dot-product proofs were
introduced in~\cite{BHIRW26}, and they have also been used for lattice
problems under ETH~\cite{AGMZ26}.

\paragraph{Organization.}
Section~\ref{sec:prelims} contains the definitions, the formal statements of
the hypotheses, and the basic facts about witness-preserving reductions.
Section~\ref{sec:lwh} is about LWH, and Section~\ref{sec:hp} about
Hamiltonian Path and QLWH. We list some open problems in
Section~\ref{sec:discussion}. Some of the proofs are in the appendix.

\section{Preliminaries}\label{sec:prelims}

\subsection{OPP algorithms}\label{sec:model}

A search problem is given by a relation $R(x,w)$ that can be decided in
polynomial time, and in which the length of a witness $w$ is bounded by a
polynomial in the length of the instance $x$. For an instance $x$ we write
$L=\abs{x}$ for its length and $n=\kappa(x)$ for its \emph{parameter}, where
$\kappa$ is a polynomial-time computable function that is polynomially bounded
in $L$. Typically $n$ is the number of variables of a formula or the number of
vertices of a graph. An instance is a \emph{yes-instance} if it has a witness.

An \emph{OPP algorithm} for $R$ is a probabilistic polynomial-time algorithm
that outputs either a witness or the symbol $\bot$. Since witnesses can be
verified, we may assume that the algorithm checks its output. We require that
a single polynomial bounds the running time on every execution, that is, for
every input and every outcome of the random coins. This cannot be relaxed to
expected polynomial time. Indeed, take any deterministic algorithm whose
running time is at most $P(L)\,2^{g(n)}$ for a known function $g$, toss
$\ceil{g(n)}$ fair coins, and run the algorithm only if all of them come up
zero. The result runs in expected polynomial time and succeeds with probability
$2^{-g(n)-O(1)}$. With expected polynomial time, every upper bound on the
running time would become a lower bound on the success probability, and there
would be no difference between the two quantities that we want to compare.

\begin{definition}\label{def:unpredictable}
Let $h(n)\ge 0$. The \emph{success exponent} $h$ is \emph{attainable} for $R$
if there are an OPP algorithm $A$ and an $n_0$ such that
$\Pr[R(x,A(x))=1]\ge 2^{-h(\kappa(x))}$ for every yes-instance $x$ with
$\kappa(x)\ge n_0$. If $h$ is not attainable, we say, following
\cite{AggarwalMaurer11}, that $R$ is \emph{$h$-unpredictable}. For a function
$s(n)$, the \emph{rate} of $R$ at the scale $s$ is the infimum of all $d\ge 0$
such that $d\cdot s(n)$ is attainable.
\end{definition}

Unpredictability is a worst-case notion about uniform algorithms: every OPP
algorithm fails on some yes-instances with arbitrarily large parameter, and
these instances may depend on the algorithm. If the rate of $R$ at the scale
$s$ is zero, it does not follow that the success exponent $o(s(n))$ is
attainable, because each constant $d>0$ may be attained by a different
algorithm. Running an OPP algorithm a polynomial number of times changes its
success exponent by $O(\log L)$, and none of our statements is sensitive to
such a change. When it is convenient, we let $h$ depend on $L$ and not only on
$n$.

For optimization problems, and for tasks whose output is only a part of a
witness, there may be no efficient way to check that an output is correct. We
use the notions of Definition~\ref{def:unpredictable} for such tasks as well.
There, an OPP algorithm is any probabilistic algorithm that runs in polynomial
time on every execution, and it succeeds if its output is correct. Algorithms
for such tasks are used only inside reductions, where a correct output is
decoded to a witness for the source instance, and this witness can be
checked.

\subsection{Compressed witnesses}\label{sec:compression}

A \emph{randomized $k$-bit witness compression} for $R$ consists of a
polynomial-time preprocessing step that, on input $x$ and a public random seed
$r$, outputs a verifier and a decoder for strings $u\in\{0,1\}^k$. For every
seed, every string that the verifier accepts must be decoded to a witness for
$x$. The compression has completeness $\gamma$ if on every yes-instance, with
probability at least $\gamma$ over the seed, some string is accepted. Unless
we say otherwise, $\gamma=1/2$. The seed is public, and its length is not
counted in $k$. We say that $R$ has \emph{compressed witnesses of length
$\ell(n)$} if there is an efficiently computable integer-valued function
$k(n)\le\ell(n)$ such that $R$ has a randomized $k(n)$-bit witness compression
on all sufficiently large yes-instances.

\begin{proposition}[\cite{AggarwalMaurer11,DNS16}]\label{prop:compression}
Let $k=k(n)$ be an efficiently computable, polynomially bounded integer.
\begin{enumerate}[label=\textup{(\roman*)}]
\item If the success exponent $k$ is attainable, then there is a randomized
$k$-bit witness compression with completeness $1/2$.
\item A randomized $k$-bit witness compression with completeness $\gamma$
gives an OPP algorithm with success probability at least $\gamma\,2^{-k}$.
\end{enumerate}
\end{proposition}

For (i) one hashes the random coins of the algorithm, and for (ii) one guesses
the compressed witness; the proof is in Section~\ref{app:compression}. Help
bits~\cite{Cai90,NRS99} behave in the same way. If a polynomial-time algorithm
finds a witness when it is given $q$ bits of help, even if they are chosen
adaptively, then replacing the help bits by coin tosses gives an OPP
algorithm with success probability $2^{-q}$.

\subsection{The two hypotheses}\label{sec:hypotheses}

\begin{hypothesis}[Linear Witness Hypothesis, LWH]\label{hyp:lwh}
There is a constant $c>0$ such that satisfiable 3-CNF formulas on $n$
variables have no compressed witnesses of length $cn$.
\end{hypothesis}

\begin{hypothesis}[Quasilinear Witness Hypothesis, QLWH]\label{hyp:qlwh}
There is a constant $c>0$ such that graphs on $n$ vertices that have a
Hamiltonian path have no compressed witnesses of length $c\,n\log_2 n$.
\end{hypothesis}

Here a clause has width at most three. The variables of a formula are
declared explicitly, so that a variable need not occur in any clause, and
duplicate clauses are removed, which makes the length of the encoding
polynomial in $n$. Graphs are undirected, and a witness is a Hamiltonian
path.

In the proofs we work with OPP algorithms. For $c>0$, let $\HSAT(c)$ be the
statement that finding a satisfying assignment of a 3-CNF formula on $n$
variables is $cn$-unpredictable, and let $\HHP(c)$ be the statement that
finding a Hamiltonian path in a graph on $n$ vertices is
$c\,n\log_2 n$-unpredictable. By Proposition~\ref{prop:compression}, LWH holds
if and only if $\HSAT(\cS)$ holds for some $\cS>0$, and QLWH holds if and only
if $\HHP(\cH)$ holds for some $\cH>0$; the short argument is in
Section~\ref{app:compression}. Whenever we assume one of the hypotheses, $\cS$
and $\cH$ denote constants for which $\HSAT(\cS)$ and $\HHP(\cH)$ hold. These
statements are stronger than saying that the success exponents $o(n)$ and
$o(n\log n)$ are not attainable. We need the stronger form because our
reductions lose a small constant in the exponent. Sparsification, for
example, costs $\eps n$ for a constant $\eps>0$, and $\eps$ has to be
smaller than a constant that is fixed in advance.

As for upper bounds on the constants, by the analysis of
Hertli~\cite{Hertli14} the PPSZ algorithm~\cite{PPSZ05} gives, for every
$\eps>0$, an OPP algorithm for \textsf{3SAT} with success probability
$2^{-(\log_2 1.30704+\eps)n}$. Hence $\cS<0.387$, and slightly better bounds
are known~\cite{Scheder24}. For Hamiltonian Path,
Proposition~\ref{prop:hpbounds} shows that $\cH<1/2$.

The algorithms of~\cite{Claude26,MazorPass26,OpenAI26} would refute LWH if
they could be turned into OPP algorithms with success probability $2^{-o(n)}$.
One obstacle is that within polynomial time they can only be run on
$(\log n)^{1+o(1)}$ variables at a time. A natural OPP algorithm for a sparse
formula guesses the values of a set of variables whose removal breaks the
formula into pieces of logarithmic size, and solves each piece by exhaustive
search. This is how one gets the success exponent $O(n/\sqrt{\log n})$ for
Independent Set on planar graphs~\cite{DNS16}. When the incidence graph of the
formula is an expander of bounded degree, however, every such set contains a
constant fraction of the variables.

\subsection{Witness-preserving reductions}\label{sec:wpr}

We now make precise the notion of a witness-preserving reduction from
Section~\ref{sec:intro}. Such a reduction may fail most of the time, as long as
we have a bound on how often it succeeds. In this subsection, all reductions
and algorithms run in polynomial time on every execution.

\begin{definition}[Witness-preserving reduction]\label{def:wpr}
A randomized reduction from a search problem $R$ to a search or optimization
problem $S$ produces on input $x$ a pair $(y,z)$, where $y$ is an instance of
$S$ and $z$ is auxiliary information, and it comes with a polynomial-time
decoder $D(x,z,w)$. An outcome $(y,z)$ is \emph{good} if $y$ has a solution
of the required quality and the decoder maps every such solution $w$ to a
witness for $x$. The reduction has \emph{retention} $\rho(x)$ if the outcome is
good with probability at least $\rho(x)$ on every yes-instance $x$.
\end{definition}

This is a randomized Levin reduction (see~\cite{Goldreich08}) in which we keep
track of the completeness, and it is the notion used for witness compression
in~\cite{AggarwalMaurer11,DNS16}. The decoder is not told whether the outcome
was good. It does not need to be, since the witness that it produces for the
source instance can be verified.

\begin{lemma}\label{lem:onecall}
Suppose that a witness-preserving reduction from $R$ to $S$ has retention at
least $2^{-a(x)}$, and that a polynomial-time algorithm for $S$ succeeds with
probability at least $2^{-b(x)}$ on every good output $y$ produced from $x$.
Then running the reduction, the algorithm, and the decoder gives an OPP
algorithm for $R$ with success probability at least $2^{-a(x)-b(x)}$. In
particular, if $R$ is $h$-unpredictable, then $a(x)+b(x)>h(\kappa(x))$ for
some yes-instances $x$ with arbitrarily large parameter.
\end{lemma}

\begin{proof}
Run the reduction, and then run the algorithm for $S$ on $y$ with independent
random coins. With probability at least $2^{-a(x)}$ the pair $(y,z)$ is good.
Conditioned on this, the algorithm outputs a solution of the required quality
with probability at least $2^{-b(x)}$, and the decoder maps it to a witness
for $x$. The second claim follows from the definition of unpredictability.
\end{proof}

Typically the parameter of every good output satisfies $K\le g(n)$, and the
algorithm for $S$ succeeds with probability at least $2^{-b(K)}$ for a
nondecreasing function $b$, so that we can take $b(x)=b(g(n))$. The lemma is
about a single call to the algorithm for $S$. If a reduction makes several
calls and needs all of them to succeed, the success probabilities can be
multiplied only if the guarantee of the algorithm applies to each instance
conditioned on everything that happened before. In this paper this happens
only in the proof of Theorem~\ref{thm:arcs}. There, each call is made on an
instance that is determined by the outcomes of the previous calls, and the
worst-case guarantee of the algorithm applies to it.

\subsection{A lower bound under a standard assumption}\label{sec:drucker}

Without any new hypothesis, the following is known.
Drucker~\cite[Theorem~1.5]{Drucker13} proved that if for some fixed
$\gamma\in(0,1)$ there is a polynomial-time algorithm that finds a satisfying
assignment of every satisfiable 3-CNF formula of description length $L$ with
probability at least $2^{-L^{\gamma}}$, then $\NP\subseteq\coNPpoly$, and
hence the polynomial hierarchy collapses~\cite{Yap83}. In this theorem the
parameter is the length of the encoding of the formula. To replace it by the
number of variables, we split the occurrences of the variables as
in~\cite{Tovey84}.

\begin{proposition}\label{prop:drucker}
Assume $\NP\not\subseteq\coNPpoly$. For every fixed $\eps\in(0,1)$ and $C>0$,
finding a satisfying assignment is $Cn^{1-\eps}$-unpredictable, even for CNF
formulas with $n$ variables, of width at most three, in which every variable
occurs at most three times.
\end{proposition}

The proof is in Section~\ref{app:drucker}. The proposition does not give a
linear rate; for instance, it does not rule out an OPP algorithm with success
probability $2^{-n/\log n}$. Also, the exponents that it rules out are below
the time exponent $O(n\log\log n/\sqrt{\log n})$ of the algorithms
of~\cite{Claude26,OpenAI26}.

\section{The Linear Witness Hypothesis}\label{sec:lwh}

In this section we show that LWH does not depend on the density of the
formulas, and we derive lower bounds for other problems from it. A 3-CNF
formula with $n$ declared variables is \emph{$D$-sparse} if it has at most
$Dn$ clauses and every variable occurs in it at most $D$ times. When we
simplify a formula we keep its set of declared variables, so that a variable
that is no longer used still counts towards the parameter.

\subsection{Sparsification}\label{sec:sparsification}

\begin{lemma}[Randomized sparsification~\cite{IPZ01,Calabro09}]
\label{lem:sparsify}
For every fixed $\eps>0$ there are a constant $D$ and a polynomial-time
algorithm that maps an $n$-variable 3-CNF formula $F$ to a $D$-sparse 3-CNF
formula $G$ on the same variables such that every satisfying assignment of $G$
satisfies $F$, and such that, if $F$ is satisfiable, then $G$ is satisfiable
with probability at least $2^{-\eps n}$, for all sufficiently large $n$.
\end{lemma}

In the terminology of Section~\ref{sec:wpr}, sparsification is thus a
witness-preserving reduction with retention $2^{-\eps n}$. The formulas $G$
that the algorithm can output are the leaves of the sparsification tree of
Impagliazzo, Paturi, and Zane~\cite{IPZ01}, and the lemma is essentially the
randomized sparsification theorem in Calabro's thesis~\cite[Theorem~5.17]
{Calabro09}. For completeness, Section~\ref{app:leaf} contains a short proof
based on the analysis in~\cite{Calabro09}.

\begin{theorem}\label{thm:sparse}
Assume $\HSAT(\cS)$. For every $0<\alpha<\cS$ there is a constant $D$ such
that finding a satisfying assignment of a $D$-sparse 3-CNF formula on $n$
variables is $\alpha n$-unpredictable. Consequently, the following are
equivalent.
\begin{enumerate}[label=\textup{(\roman*)}]
\item LWH.
\item For some constants $D$ and $\alpha>0$, finding a satisfying assignment
of a $D$-sparse 3-CNF formula on $n$ variables is $\alpha n$-unpredictable.
\item For some constant $\beta>0$, finding a satisfying assignment is
$\beta n$-unpredictable for CNF formulas with $n$ variables, of width at most
three, in which every variable occurs at most three times.
\end{enumerate}
\end{theorem}

\begin{proof}
We first prove the statement about $D$-sparse formulas, which also gives the
implication from (i) to (ii). Fix $\eps>0$ with $\eps+\alpha<\cS$, and let $D$
be the constant that Lemma~\ref{lem:sparsify} gives for this $\eps$. Suppose
that some OPP algorithm succeeds on $D$-sparse formulas with probability
$2^{-\alpha n}$. Sparsify the input formula and run this algorithm on the
result. On every sufficiently large satisfiable formula we succeed with
probability at least $2^{-\eps n}\,2^{-\alpha n}>2^{-\cS n}$, contradicting
$\HSAT(\cS)$. Both (ii) and (iii) imply (i), because the formulas in (ii) and
in (iii) are 3-CNF formulas.

It remains to derive (iii) from (i). We sparsify with $\eps=\cS/2$ and the
corresponding $D$, and then split the occurrences of the variables as in the
proof of Proposition~\ref{prop:drucker}: we discard the variables that do not
occur, give every occurrence of a literal a new variable, and tie the copies
of each variable together by a cycle of implications. The resulting formula
has $q\le 3Dn$ variables, and each of them occurs at most three times. A
satisfying assignment of this formula gives a satisfying assignment of the
sparse formula, in which the discarded variables can take arbitrary values.
Let $\beta=\cS/(12D)$, and suppose that some OPP algorithm succeeds on this
class with probability $2^{-\beta q}$. Composing it with the reduction, we
succeed with probability at least $2^{-(\cS/2)n-\beta q}\ge 2^{-3\cS n/4}$,
which contradicts (i). When $q$ is below a fixed threshold, we solve the
formula by exhaustive search, so that the running time remains bounded by a
fixed polynomial.
\end{proof}

The density $D$ depends on the loss $\cS-\alpha$ and can be large, so the
theorem does not give a single rate for all densities. Part~(iii) gives a
fixed class of formulas with a positive rate, but since splitting the
occurrences creates new variables, this rate may be much smaller than
$\cS$.

\begin{remark}[Hypotheses on the running time]\label{rem:runtime}
Suppose that \textsf{3SAT} requires time $2^{n/g(n)}$ for a nondecreasing
function $g(n)\to\infty$; a hypothesis on the running time that is consistent
with the algorithms of~\cite{Claude26,OpenAI26} cannot assume more. The
reduction of Lemma~\ref{lem:sparsify} has $2^{\eps n}$ branches, so we have to
take $\eps\le 1/(2g(n))$. For clauses of width three, the density in the
sparsification lemma is polynomial in $1/\eps$~\cite{CIP06}, and so the sparse
formulas have density $D=g(n)^{O(1)}$. Now take a reduction that maps a
formula with $n$ variables and $m$ clauses to an instance with parameter $K$,
where $n\le K=O(n+m)$. On the sparse formulas, $n\le K\le n\,g(n)^{O(1)}$, and
the lower bound that we obtain for the target problem is
$2^{K/g(K)^{O(1)}}$. For example, Weak ETH gives lower bounds of the form
$2^{K^{1-\eps}}$~\cite{MITHardness26}. Under $\HSAT(\cS)$, the proof of
Theorem~\ref{thm:sparse} uses a constant $\eps<\cS$ and a constant density,
and the rate for the target problem is smaller than $\cS$ only by a constant
factor.
\end{remark}

\subsection{Classical problems}\label{sec:classical}

Lower bounds under LWH are proved in the same way as under ETH, by
sparsification followed by a reduction of linear size.

\begin{theorem}\label{thm:transfer}
Assume $\HSAT(\cS)$. Let $Q$ be a search or optimization problem with
parameter $K$ whose instances of bounded parameter can be solved in polynomial
time. Suppose that for every fixed $D$ there are a constant $A_D>0$ and a
polynomial-time witness-preserving reduction from $D$-sparse 3-CNF formulas on
$n$ variables to $Q$, with retention at least $2^{-o(n)}$, whose good outputs
have parameter $K\le A_D\,n$. Let $0<\eps<\cS$, and let $D$ be the density
that Lemma~\ref{lem:sparsify} gives for $\eps$. Then the success exponent
$\delta K$ is not attainable for $Q$ for any $\delta\ge 0$ with
$\eps+A_D\,\delta<\cS$. In particular, under LWH the success exponent $o(K)$
is not attainable for~$Q$.
\end{theorem}

\begin{proof}
Suppose that some OPP algorithm $T$ succeeds with probability at least
$2^{-\delta K}$ on every yes-instance of $Q$ with $K\ge k_0$. Given a formula
$F$ on $n$ variables, we sparsify it, apply the reduction to the sparse
formula, solve the resulting instance (by $T$ if its parameter is at least
$k_0$, and directly otherwise), decode, and verify. Let $F$ be satisfiable,
and let $n$ be sufficiently large. The sparse formula is satisfiable with
probability at least $2^{-\eps n}$. Conditioned on this, the outcome of the
reduction is good with probability at least $2^{-o(n)}$, and then the
instance is solved with probability at least
$2^{-\delta K}\ge 2^{-\delta A_D n}$. Altogether, we find a satisfying
assignment of $F$ with probability at least
$2^{-(\eps+A_D\delta+o(1))n}>2^{-\cS n}$, which contradicts $\HSAT(\cS)$. For
the last statement, note that if the success exponent $o(K)$ is attainable
then so is $\delta K$ for every $\delta>0$, and take $\eps=\cS/2$ and
$\delta=\cS/(4A_D)$.
\end{proof}

\begin{corollary}\label{cor:classical}
Under LWH, the success exponent $o(K)$ is not attainable for Independent Set,
Vertex Cover, and 3-Coloring on $K$ vertices, for Subset Sum with $K$ items,
and for Hamiltonian Path on $K$ vertices.
\end{corollary}

The reductions are those of Karp~\cite{Karp72} and of Garey, Johnson, and
Stockmeyer~\cite{GJS76,GareyJohnson79}, and they are deterministic. For each
of them one has to check how the parameter grows and how witnesses are
decoded, which we do in Section~\ref{app:classical}; the statement about
Hamiltonian Path is Proposition~\ref{prop:hpbounds}(ii). For Subset Sum the
parameter is the number of items and not the length of the encoding: the
instances consist of $K$ numbers with $O(K)$ bits each. If we start from Proposition~\ref{prop:drucker} instead of LWH
and skip the sparsification, the same reductions show that under
$\NP\not\subseteq\coNPpoly$ the success exponent $K^{1-\eps}$ is not
attainable for these problems, for every fixed $\eps\in(0,1)$.

\subsection{Approximating the nearest codeword}\label{sec:ncp}

A gap reduction need not come with a way to decode a good solution of the
target instance into a witness for the source instance. This is harmless for
lower bounds on the running time. Here, however, we obtain one successful
approximation, with a very small probability, and we have to recover a witness
from it. We show that the reduction of Bitansky, Harsha, Ishai,
Rothblum, and Wu~\cite{BHIRW26} to the Nearest Codeword Problem, which is
based on their dot-product proofs, can be decoded in this way. They used it to
prove lower bounds on the running time under
ETH~\cite[Theorem~1.4]{BHIRW26}.

\begin{theorem}\label{thm:ncp}
Assume LWH. There are constants $a,b,c>0$ and $\gamma>1$ such that no
polynomial-time algorithm has success probability at least $2^{-cN}$ on every
sufficiently large instance of the following problem. The input consists of a
generator matrix of a binary linear code $C$ of length $N$, dimension at least
$aN$, and minimum distance at least $bN$, and of a target $y\in\F_2^N$. The
algorithm succeeds if it outputs a codeword whose distance from $y$ is at most
$\gamma$ times the distance from $y$ to $C$.
\end{theorem}

A uniformly random codeword is a closest one with probability at least
$2^{-N}$, so the bound is tight up to the constant in the exponent. We
outlined the proof in Section~\ref{sec:intro}, and the details are in
Section~\ref{app:sec4}. Since the proof uses sparsification, it needs the
linear rate of LWH. Note also that the code depends on the formula.

\section{Hamiltonian Path and the Quasilinear Witness Hypothesis}\label{sec:hp}

In this section, graphs are undirected unless we say otherwise.

\subsection{Bounds on the witness length}\label{sec:hpbounds}

\begin{proposition}\label{prop:hpbounds}
The following hold for finding a Hamiltonian path in a graph on $n$ vertices.
\begin{enumerate}[label=\textup{(\roman*)}]
\item There is an OPP algorithm that finds a Hamiltonian path in every
$n$-vertex graph that has one, undirected or directed, with probability at
least
\[
  \frac{\floor{n/2}!}{2\,n!}\;=\;2^{-\frac12 n\log_2 n+\Omega(n)}.
\]
\item Under LWH, there is a constant $d>0$ such that the success exponent
$dn$ is not attainable.
\item If $\NP\not\subseteq\coNPpoly$, then for every fixed $\eps\in(0,1)$ the
success exponent $n^{1-\eps}$ is not attainable.
\end{enumerate}
\end{proposition}

The proof is in Section~\ref{app:hpbounds}. For (i), we guess the vertices at
the odd positions of the path, in order. Assigning the other vertices to the
slots between them is a bipartite matching problem~\cite{HopcroftKarp73}, and
every Hamiltonian path gives one guess that succeeds. In particular,
$\HHP(c)$ is false for every $c\ge 1/2$. For (ii) and (iii) we use the chain
of reductions from \textsf{3SAT} through Vertex Cover to Hamiltonian
Cycle~\cite{Karp72,GareyJohnson79}, which is witness-preserving and produces
graphs with $O(n)$ vertices. Whether Hamiltonian Path has compressed witnesses
of length $O(n)$ is the question raised
in~\cite{PaturiPudlak10,Paturi15slides,Nederlof16notes}.

We do not know how to turn any of the known exact algorithms into an OPP
algorithm with a better exponent. Dynamic
programming~\cite{Bellman62,HeldKarp62}, inclusion--exclusion over subsets of
vertices~\cite{Karp82}, and the determinant sums of
Bj\"orklund~\cite{Bjorklund14} all compute a quantity that is a sum of
$2^{\Omega(n)}$ terms, and no single term certifies that a Hamiltonian path
exists. Nor does the matching argument of part~(i) seem to extend. If we
guess the vertices at every third position, this costs only
$\frac13 n\log_2 n$ bits, but then every gap has to be filled by two adjacent
vertices, the gaps are no longer independent of each other, and we do not see
how to complete the path in polynomial time. Completing it by a second round
of guessing costs another $\frac13 n\log_2 n$ bits, which is more than we
saved.

Next we show that the hard instances for OPP algorithms must be dense. For a
graph $H$, let
\[
  B(H)=\sum_{v\in V(H)}\log_2\bigl(d_H(v)+1\bigr).
\]

\begin{proposition}\label{prop:sparsetrial}
There is an OPP algorithm that finds a Hamiltonian path in every graph $H$
that has one with probability at least $\frac12\,2^{-B(H)}$. If $H$ has $N$
vertices, maximum degree $\Delta$, and $m$ edges, then
$B(H)\le N\log_2(\Delta+1)$ and $B(H)\le N\log_2(1+2m/N)$.
\end{proposition}

\begin{proof}
The algorithm makes one choice for every vertex: either one of its neighbors,
which is to be its successor on the path, or a special symbol saying that the
path ends at this vertex. There are $P=\prod_v(d_H(v)+1)=2^{B(H)}$ possible
vectors of choices. To sample one, we draw $\ceil{\log_2 P}$ fair bits, fail if
their value is at least $P$, and otherwise interpret the value as a vector of
choices. Every vector is then chosen with probability at least $1/(2P)$.
Having chosen a vector, we check whether the successors form a single path
through all the vertices. A Hamiltonian path, taken with one of its two
orientations, corresponds to a vector that passes this check, and the first
claim follows. The bound in terms of the maximum degree is immediate. For the
bound in terms of the number of edges, recall that $\sum_v d_H(v)=2m$ and use
the concavity of the logarithm.
\end{proof}

The same argument works for directed graphs, with $d_H(v)$ replaced by the
outdegree of $v$, and, without the special symbol, it finds Hamiltonian cycles
with probability at least $\frac12\prod_v d_H(v)^{-1}$. Hence the success
exponent $o(n\log n)$ is attainable on graphs with $n^{1+o(1)}$ edges, and the
hard instances for QLWH must have $n^{1+\Omega(1)}$ edges.

\subsection{Finding a part of a path}\label{sec:arcs}

Let $G$ be a directed graph on $n$ vertices that has a Hamiltonian path. For
functions $k(n)$ and $b(n)$, consider the following task: output a list of at
most $b(n)$ ordered pairs of vertices such that at least $k(n)$ distinct pairs
in the list are arcs of one Hamiltonian path of $G$. The list may contain
pairs that are not arcs of $G$, and the algorithm need not know which of the
pairs are correct. Recall that $\eDHP$ denotes the rate of finding a
Hamiltonian path in a directed graph at the scale $n\log_2 n$.

\begin{theorem}\label{thm:arcs}
Let $1\le k(n)\le n-1$ and $n-1\le b(n)\le n^{1+o(1)}$, with
$\log(n/k(n))=o(\log n)$. At the scale $k(n)\log_2 n$, the rate of the task
above is exactly $\eDHP$.
\end{theorem}

The theorem is an identity between rates, and it holds without any
hypothesis. If the rates are zero, it says that for every $d>0$ some OPP
algorithm, which may depend on $d$, finds a list as above with probability
$2^{-dk(n)\log_2 n}$.

\begin{proof}
We use the following fact several times. If the elements of a set of size $M$
can be ranked and unranked in polynomial time, then any specified element can
be guessed with probability at least $1/(2M)$: sample a rank with
$\ceil{\log_2 M}$ bits, and reject if it is out of range. We write $k=k(n)$,
and note that $k=n^{1-o(1)}$. If one of the algorithms below needs a value of
$k(\cdot)$ or $b(\cdot)$ that is not efficiently computable, it guesses the
value. This costs $O(\log n)=o(k\log n)$ in the exponent in the first part of
the proof, and $O(\log m)=o(k(m)\log m)$ per round in the second.

\emph{From the whole path to $k$ arcs.} Suppose that the success exponent
$dn\log_2 n$ is attainable for finding a Hamiltonian path in a directed graph.
For the analysis, fix a Hamiltonian path $P$ of $G$, and let $p=k+1$. We guess
the set of the first $p$ vertices of $P$, and also which of them is the first
vertex $s$ of $P$ and which is the last vertex $t$ among these $p$. This costs
at most
\[
  \ceil*{\log_2\biggl(\binom{n}{p}\,p(p-1)\biggr)}
  \;\le\; p\log_2(en/p)+O(\log n)\;=\;o(k\log n)
\]
bits, where the last step uses the assumption $\log(n/k)=o(\log n)$. We take
the subgraph induced by the guessed set and delete from it the arcs that enter
$s$ and the arcs that leave $t$. If the guess is correct, the first $p$
vertices of $P$ still form a Hamiltonian path of this graph, and every
Hamiltonian path of this graph starts at $s$ and ends at $t$. We run the
algorithm for the whole path on this graph, which has $p$ vertices, append the
remaining vertices to its output in an arbitrary order, and output the list of
the $n-1$ consecutive pairs of the resulting permutation. The first $k$ pairs
of this list are arcs of a Hamiltonian path of $G$, namely of the path that
was found, followed by the rest of $P$. Since $p\log_2 p=(1+o(1))k\log_2 n$,
the list is as required with probability at least
$2^{-(d+o(1))k\log_2 n}$. Hence the rate of the task is at most $\eDHP$.

\emph{From $k$ arcs to the whole path.} Suppose that an OPP algorithm $T$ for
the task succeeds with probability at least $2^{-d\,k(m)\log_2 m}$ on every
graph with $m\ge m_T$ vertices that has a Hamiltonian path. One round of our
algorithm looks as follows. We run $T$ on the current graph, which has $m$
vertices, and abort if its list contains fewer than $k(m)$ distinct pairs.
Then we guess a subset of $k(m)$ distinct pairs of the list. If $T$ succeeded,
some such subset consists of arcs of one Hamiltonian path, and guessing it
costs at most
\[
  1+\log_2\binom{b(m)}{k(m)}
  \;\le\; 1+k(m)\log_2\bigl(e\,b(m)/k(m)\bigr)\;=\;o(k(m)\log m)
\]
bits. We abort if one of the guessed pairs is not an arc, or if the guessed
arcs do not form a collection of vertex-disjoint directed paths. Otherwise we
contract each of these paths to a single vertex (a vertex that is not covered
counts as a path with one vertex), and we put an arc from one contracted path
to another if and only if there is an arc from the last vertex of the first to
the first vertex of the second. If the guessed arcs belong to one Hamiltonian
path, then the contracted graph has a Hamiltonian path. Whether or not the
guess was correct, every Hamiltonian path of the contracted graph gives a
Hamiltonian path of the current graph, by expanding the contracted paths in
order. For a single correct arc returned by an oracle, this contraction is the
operation used by Gro{\ss}e, Rothe, and Wechsung~\cite{GRW02}.

Putting the two steps together, a round succeeds with probability at least
$2^{-(d+\eta_m)k(m)\log_2 m}$ on every graph with $m\ge m_T$ vertices that has
a Hamiltonian path, where $\eta_m\to 0$. Now fix $\eta>0$, and choose
$M\ge m_T$ such that $\eta_m\le\eta$ for all $m\ge M$. The algorithm performs
rounds, with fresh random coins each time, as long as the current graph has at
least $M$ vertices, and then it finds a Hamiltonian path of the remaining
graph by exhaustive search, which takes time $O_M(1)$. A round that does not
abort removes exactly $k(m)\ge 1$ vertices, so there are at most $n$ rounds
and the running time is polynomial. Let $m_0=n,m_1,m_2,\ldots$ be the numbers
of vertices at the beginning of the successive rounds. If all the guesses so
far were correct, the current graph has a Hamiltonian path and the guarantee
of $T$ applies to it. Multiplying over the rounds, we find a Hamiltonian path
of $G$ with probability at least $2^{-(d+\eta)\sum_i k(m_i)\log_2 m_i}$, and
\[
  \sum_i k(m_i)\log_2 m_i\;\le\;\log_2 n\sum_i(m_i-m_{i+1})\;\le\; n\log_2 n.
\]
Hence $\eDHP\le d+\eta$. Since $\eta>0$ was arbitrary and $d$ can be taken
arbitrarily close to the rate of the task, $\eDHP$ is at most the rate of the
task.
\end{proof}

At a linear scale, the cost of the guesses in this proof would be comparable
to the value of the arcs, and we do not know of an analogue of
Theorem~\ref{thm:arcs} there. This is one reason for stating QLWH at the scale
$n\log n$, and not as the weaker assertion that the success exponent $O(n)$
is not attainable. The other reason is that Theorem~\ref{thm:hpsparse} below
needs a positive constant at this scale.

Theorem~\ref{thm:arcs} is about directed graphs, whereas QLWH is stated for
undirected graphs. The two rates are within a constant factor of each other.

\begin{lemma}\label{lem:directed}
$\eHP\le\eDHP\le 3\,\eHP$.
\end{lemma}

\begin{proof}
The first inequality holds because an undirected graph can be regarded as a
directed graph with two opposite arcs for every edge. For the second
inequality we use the standard reduction~\cite{Karp72}. Let $G$ be a directed
graph on $n$ vertices that has a Hamiltonian path. We guess the first vertex
$s$ and the last vertex $t$ of such a path; the guess is correct with
probability at least $1/(2n^2)$. Then we construct an undirected graph $G'$ on
$3n+2$ vertices. Every vertex $v$ of $G$ is replaced by three vertices
$v_{\mathrm{in}},v_{\mathrm{mid}},v_{\mathrm{out}}$ and the two edges
$v_{\mathrm{in}}v_{\mathrm{mid}}$ and $v_{\mathrm{mid}}v_{\mathrm{out}}$. For
every arc $(u,v)$ of $G$ with $u\neq v$ there is an edge
$u_{\mathrm{out}}v_{\mathrm{in}}$. Finally, there are two more vertices $s'$
and $t'$, where $s'$ is adjacent only to $s_{\mathrm{in}}$ and $t'$ is
adjacent only to $t_{\mathrm{out}}$.

A Hamiltonian path of $G$ from $s$ to $t$ gives a Hamiltonian path of $G'$
from $s'$ to $t'$ that visits the three vertices of each $v$ in the order
$v_{\mathrm{in}},v_{\mathrm{mid}},v_{\mathrm{out}}$. Conversely, let $P'$ be
any Hamiltonian path of $G'$. Its endpoints are $s'$ and $t'$, since these
vertices have degree one. Hence every vertex $v_{\mathrm{mid}}$ is an internal
vertex of $P'$, and since it has degree two, its neighbors on $P'$ are
$v_{\mathrm{in}}$ and $v_{\mathrm{out}}$. Follow $P'$ from $s'$. It enters
$s_{\mathrm{in}}$ and continues to $s_{\mathrm{mid}}$ and $s_{\mathrm{out}}$.
From a vertex $u_{\mathrm{out}}$ it continues either to $t'$, in which case
$u=t$ and the path ends, or to some $v_{\mathrm{in}}$ such that $(u,v)$ is an
arc of $G$, and then to $v_{\mathrm{mid}}$ and $v_{\mathrm{out}}$. So the order
in which $P'$ visits the triples is a Hamiltonian path of $G$ from $s$ to $t$,
and it can be read off from $P'$.

This is a witness-preserving reduction with retention at least $1/(2n^2)$. If
the success exponent $dN\log_2 N$ is attainable for undirected graphs on $N$
vertices, then by Lemma~\ref{lem:onecall} we find a Hamiltonian path of $G$
with probability at least
$\frac{1}{2n^2}\,2^{-d(3n+2)\log_2(3n+2)}=2^{-(3d+o(1))n\log_2 n}$. Hence
$\eDHP\le 3\,\eHP$.
\end{proof}

\begin{corollary}\label{cor:arcs}
QLWH holds if and only if there is a constant $c'>0$ such that no OPP
algorithm outputs, with probability at least $2^{-c'n}$ on every sufficiently
large directed graph that has a Hamiltonian path, a list of $n$ ordered pairs
that contains $\floor{n/\log_2 n}$ distinct arcs of one Hamiltonian path.
\end{corollary}

\begin{proof}
By Lemma~\ref{lem:directed} and the discussion in
Section~\ref{sec:hypotheses}, QLWH holds if and only if $\eDHP>0$. Apply
Theorem~\ref{thm:arcs} with $k(n)=\floor{n/\log_2 n}$ and $b(n)=n$. The scale
is then $k(n)\log_2 n=(1-o(1))n$, and so the rate of the task at the scale $n$
is $\eDHP$.
\end{proof}

\subsection{Sparsification and reductions to problems with short witnesses}
\label{sec:hpsparse}

We now combine Proposition~\ref{prop:sparsetrial} with QLWH.

\begin{theorem}\label{thm:hpsparse}
Assume $\HHP(\cH)$. Let a polynomial-time witness-preserving reduction map
$n$-vertex instances of Hamiltonian Path to graphs $H$ with retention at least
$2^{-a(n)}$, and suppose that every good output satisfies $B(H)\le b(n)$. Then
\[
  a(n)+b(n)+1>\cH\,n\log_2 n
\]
for infinitely many $n$. In particular, if the good outputs have $O(n)$
vertices and at most $n^{1+o(1)}$ edges, then
$a(n)\ge(\cH-o(1))\,n\log_2 n$ for infinitely many $n$.
\end{theorem}

\begin{proof}
Run the reduction, apply the algorithm of Proposition~\ref{prop:sparsetrial}
to its output, decode, and verify. By Lemma~\ref{lem:onecall} this succeeds
with probability at least $2^{-a(n)-b(n)-1}$. If the displayed inequality
failed for all sufficiently large $n$, this would contradict $\HHP(\cH)$. For
the second statement, let $C$ be a constant such that the good outputs have at
most $Cn$ vertices. Pad the degree sequence with zeroes so that it has
$\ceil{Cn}$ entries. By the concavity of the logarithm,
$B(H)\le\ceil{Cn}\log_2(1+2n^{1+o(1)}/\ceil{Cn})=o(n\log n)$.
\end{proof}

The proof uses only Proposition~\ref{prop:sparsetrial}. By the remark after
that proposition, the theorem also holds for reductions whose outputs are
directed graphs, with outdegrees in place of degrees, and for reductions whose
outputs are instances of Hamiltonian Cycle.

Suppose, for example, that an instance is written as a disjunction of
$2^{\ell(n)}$ instances with $O(n)$ vertices and $n^{1+o(1)}$ edges, in such a
way that each of them can be computed in polynomial time from its index and
witnesses are preserved. Choosing the index at random gives a reduction with
retention $2^{-\ell(n)}$, and so $\ell(n)\ge(\cH-o(1))\,n\log_2 n$ for
infinitely many $n$. The matching argument of
Proposition~\ref{prop:hpbounds}(i) is a reduction of this kind with
$\ell(n)=\frac12 n\log_2 n+O(n)$ whose outputs are paths. For \textsf{3SAT}, on
the other hand, $\ell(n)=\eps n$ suffices for every $\eps>0$
(Lemma~\ref{lem:sparsify}). We believe that the difference comes from the
witnesses. An assignment has one bit per variable, whatever the density of the
formula is, whereas a Hamiltonian path can be described with $O(1)$ bits per
vertex only when the graph is sparse.

\begin{remark}[Sparsification in subexponential time]\label{rem:subexp}
The restriction to polynomial time in Theorem~\ref{thm:hpsparse} cannot be
dropped. The subexponential algorithms for Hamiltonicity of~\cite{ELSX26a}
and~\cite{KKN26} both begin by sparsifying the graph. In~\cite{ELSX26a}, a
deterministic algorithm with running time $2^{O(n/\log n)}$ lists
$2^{O(n/\log n)}$ spanning subgraphs of a directed graph on $n$ vertices, each
of maximum outdegree $O(\log^4 n)$, such that one of them has a Hamiltonian
cycle if the graph has one. Apply this to an undirected graph $G$ on $n$
vertices, regarded as a directed graph, to which we add a new vertex with arcs
to and from all other vertices; the Hamiltonian cycles of the new graph
correspond to the Hamiltonian paths of $G$. Apart from its running time, the
result is a reduction as in Theorem~\ref{thm:hpsparse}, with Hamiltonian
cycles and outdegrees in the target, $a(n)=O(n/\log n)$, and
$b(n)=O(n\log\log n)$.

The running time comes from the following construction~\cite{ELSX26a}. Let
$r=\Theta(n/\log^2 n)$ and $d=O(\log^4 n)$. For every pair of sets $X,Y$ of
$r$ vertices and every \emph{routing} for them, a family $F$ contains the first
perfect matching of arcs from $X$ to $Y$, in a fixed order, that completes the
routing. Each subgraph in the list is determined by a set $Z$ of fewer than
$r$ arcs, and consists of the arcs that occur in at least a $1/d$ fraction of
the members of $F$ that contain $Z$. Membership in $F$ is tested by going over
all $r!$ routings and all $r!$ matchings, and $F$ has $n^{O(r)}$ members. We
do not know how to compute, or even sample, one of the subgraphs in polynomial
time. The sparsification of~\cite{KKN26} is based on the container method.

Computing the list, choosing one of the subgraphs at random, and guessing a
successor for every vertex among its out-neighbors in this subgraph gives an
algorithm that runs in time $2^{O(n/\log n)}$ on every execution and finds a
Hamiltonian cycle with probability
$2^{-O(n/\log n)}\cdot 2^{-O(n\log\log n)}=2^{-O(n\log\log n)}$. With the
vertex added above, this finds a Hamiltonian path of $G$. So in time
$2^{O(n/\log n)}$, the success exponent $o(n\log n)$ is attainable. This time
bound is far below the running time of the algorithms of~\cite{ELSX26a,KKN26},
and the sparsification does not use the counting algorithms.

On the other hand, Theorem~\ref{thm:arcs} with $k(n)=n-1$ shows that for
every $n-1\le b(n)\le n^{1+o(1)}$ the following task has rate exactly $\eDHP$
at the scale $n\log_2 n$: given a directed graph that has a Hamiltonian path,
output a spanning subgraph with at most $b(n)$ arcs that also has a
Hamiltonian path. (A list as in Theorem~\ref{thm:arcs} becomes such a
subgraph once the pairs that are not arcs are removed.) Hence QLWH holds if
and only if, for some $c>0$, no polynomial-time algorithm performs this kind
of sparsification with probability $2^{-cn\log_2 n}$ on all sufficiently large
inputs, while in time $2^{O(n/\log n)}$ it can be done with probability
$2^{-O(n/\log n)}$ and $b(n)=O(n\log^4 n)$.
\end{remark}

Next we consider reductions from Hamiltonian Path to problems with short
witnesses. Under QLWH, such a reduction must increase the parameter by a
logarithmic factor.

\begin{corollary}\label{cor:shortwitness}
Assume $\HHP(\cH)$. Let $Q$ be a search problem with parameter $K$ whose
witnesses are strings of $K$ bits, and let a polynomial-time
witness-preserving reduction from $n$-vertex Hamiltonian Path to $Q$ have
retention at least $2^{-a(n)}$ and good outputs with parameter at most
$K(n)$. Then $a(n)+K(n)>\cH\,n\log_2 n$ for infinitely many $n$. In
particular, a reduction with retention $2^{-o(n\log n)}$ to \textsf{3SAT}, to
circuit satisfiability, or to Independent Set produces instances with
$\Omega(n\log n)$ variables, inputs, or vertices for infinitely many $n$.
\end{corollary}

\begin{proof}
Guessing a witness for $Q$ succeeds with probability $2^{-K}$ on every
yes-instance, and the claim follows from Lemma~\ref{lem:onecall}.
\end{proof}

For circuits, and for CNF formulas of unbounded width, the bound in
Corollary~\ref{cor:shortwitness} is tight, since the position of every vertex
can be written in binary with $n\ceil{\log_2 n}$ variables. For \textsf{3SAT}
we do not know whether $O(n\log n)$ variables suffice.

Finally, consider the problem of finding a path on $k$ vertices in a graph on
$N$ vertices. Color the vertices at random with $k$ colors, and look for a
path whose sequence of colors is $1,\ldots,k$. This variant of color
coding~\cite{AYZ95} runs in polynomial time and succeeds with probability at
least $k^{-k}$, so the problem has compressed witnesses of length
$O(k\log k)$~\cite{DNS16}. Since Hamiltonian Path is the case $k=N$, under
QLWH the success exponent $o(k\log k)$ is not attainable. Drucker, Nederlof,
and Santhanam~\cite[Open Problem~5]{DNS16} asked for a problem that has
witness compression to a quasilinear number of bits but not to a linear
number of bits, under a standard assumption. Since we need a new hypothesis,
their question remains open.

\section{Open problems}\label{sec:discussion}

We end with some questions.
\begin{enumerate}
\item Does \textsf{3SAT} have compressed witnesses of length $o(n)$? In the
other direction, the lower bound $n^{1-\eps}$ that holds under
$\NP\not\subseteq\coNPpoly$ is below the time exponent
$O(n\log\log n/\sqrt{\log n})$ of the new algorithms. Can it be improved so
that it exceeds the time exponent?
\item Does Hamiltonian Path have compressed witnesses of length $O(n)$, or
even of length $(\frac12-\eps)n\log_2 n$? By Corollary~\ref{cor:arcs}, in
order to refute QLWH it is enough to output, with probability $2^{-o(n)}$, a
list of $n$ ordered pairs that contains $n/\log_2 n$ distinct arcs of one
Hamiltonian path. By Remark~\ref{rem:subexp}, it is also enough to compute one of the
subgraphs of the sparsification of~\cite{ELSX26a} in polynomial time, even
with much weaker parameters.
\item Does LWH imply QLWH? Under ETH, problems whose witnesses are essentially
permutations of $k$ elements, such as $k\times k$ Permutation Clique, cannot be
solved in time $2^{o(k\log k)}$~\cite{LMS18}. Hamiltonian Path is different,
since it can be solved in time $2^n\,\poly(n)$. A lower bound of order
$n\log n$ on its witness length therefore cannot come from a lower bound on
the running time.
\item Can LWH be derived from an assumption that does not refer to the success
probability? For circuits of polynomial size, Paturi and
Pudl\'ak~\cite{PaturiPudlak10} obtained a result of this kind from an
amplification lemma.
\item Which other lower bounds under ETH are proved by reductions that are
witness-preserving, or can be made so? We do not know how to handle, in
general, reductions that call a decision procedure many times, and gap
reductions. Theorem~\ref{thm:ncp} shows that the gap reduction
of~\cite{BHIRW26} can be decoded. Are there others with this property?
\end{enumerate}

\section*{Use of AI tools}

This work is a result of hypotheses and their implications that the author
has been thinking about for quite some time. The refutation of ETH made the
hypotheses seem more relevant and worth pursuing.

AI systems (Fable 5.2 and ChatGPT 6.2) were used substantially in developing,
checking, and drafting the results and their proofs, in the literature search,
and in writing and revising the text. The author takes responsibility for all
the statements and proofs.

{\small
\bibliographystyle{alpha}
\bibliography{unpredictability}

@inproceedings{AggarwalMaurer11,
  author    = {Divesh Aggarwal and Ueli Maurer},
  title     = {The Leakage-Resilience Limit of a Computational Problem Is Equal to Its Unpredictability Entropy},
  booktitle = {Advances in Cryptology -- ASIACRYPT 2011},
  editor    = {Dong Hoon Lee and Xiaoyun Wang},
  series    = {Lecture Notes in Computer Science},
  volume    = {7073},
  pages     = {686--701},
  publisher = {Springer},
  year      = {2011},
  doi       = {10.1007/978-3-642-25385-0_37}
}

@inproceedings{ABGS21,
  author    = {Divesh Aggarwal and Huck Bennett and Alexander Golovnev and Noah Stephens{-}Davidowitz},
  title     = {Fine-Grained Hardness of {CVP(P)} -- Everything That We Can Prove (and Nothing Else)},
  booktitle = {Proceedings of the 2021 ACM-SIAM Symposium on Discrete Algorithms (SODA 2021)},
  pages     = {1816--1835},
  publisher = {SIAM},
  year      = {2021}
}

@inproceedings{AGMZ26,
  author    = {Divesh Aggarwal and Rishav Gupta and Aditya Morolia and Chuanqi Zhang},
  title     = {Mind the Gap? {N}ot for {SVP} Hardness under {ETH}!},
  booktitle = {53rd International Colloquium on Automata, Languages, and Programming (ICALP 2026)},
  series    = {Leibniz International Proceedings in Informatics (LIPIcs)},
  volume    = {374},
  pages     = {8:1--8:24},
  publisher = {Schloss Dagstuhl -- Leibniz-Zentrum f{\"u}r Informatik},
  year      = {2026},
  doi       = {10.4230/LIPIcs.ICALP.2026.8}
}

@misc{ALPPW26,
  author       = {Josh Alman and Baitian Li and Neha Pant and Kevin Pratt and Ryan Williams},
  title        = {Finding Hypercliques Faster Than Brute Force},
  howpublished = {arXiv:2611.05082},
  year         = {2026},
  note         = {\url{https://arxiv.org/abs/2611.05082}}
}

@article{AYZ95,
  author  = {Noga Alon and Raphael Yuster and Uri Zwick},
  title   = {Color-Coding},
  journal = {Journal of the ACM},
  volume  = {42},
  number  = {4},
  pages   = {844--856},
  year    = {1995},
  doi     = {10.1145/210332.210337}
}

@article{Bellman62,
  author  = {Richard Bellman},
  title   = {Dynamic Programming Treatment of the Travelling Salesman Problem},
  journal = {Journal of the ACM},
  volume  = {9},
  number  = {1},
  pages   = {61--63},
  year    = {1962}
}

@inproceedings{BGS17,
  author    = {Huck Bennett and Alexander Golovnev and Noah Stephens{-}Davidowitz},
  title     = {On the Quantitative Hardness of {CVP}},
  booktitle = {Proceedings of the 58th Annual IEEE Symposium on Foundations of Computer Science (FOCS 2017)},
  pages     = {13--24},
  publisher = {IEEE Computer Society},
  year      = {2017},
  doi       = {10.1109/FOCS.2017.11}
}

@article{BHIRW26,
  author  = {Nir Bitansky and Prahladh Harsha and Yuval Ishai and Ron D. Rothblum and David J. Wu},
  title   = {Dot-Product Proofs and Their Applications},
  journal = {SIAM Journal on Computing},
  year    = {2026},
  doi     = {10.1137/25M1751505},
  note    = {Published online June 2026. Theorem numbering cited here is from ECCC TR24-114, revision 2, December 2025; conference version in FOCS 2024}
}

@article{Bjorklund14,
  author  = {Andreas Bj{\"o}rklund},
  title   = {Determinant Sums for Undirected {H}amiltonicity},
  journal = {SIAM Journal on Computing},
  volume  = {43},
  number  = {1},
  pages   = {280--299},
  year    = {2014},
  doi     = {10.1137/110839229},
  note    = {Preliminary version in FOCS 2010}
}

@phdthesis{Calabro09,
  author = {Chris Calabro},
  title  = {The Exponential Complexity of Satisfiability Problems},
  school = {University of California, San Diego},
  year   = {2009},
  note   = {\url{https://escholarship.org/uc/item/0pk5w64k}}
}

@inproceedings{CIP06,
  author    = {Chris Calabro and Russell Impagliazzo and Ramamohan Paturi},
  title     = {A Duality between Clause Width and Clause Density for {SAT}},
  booktitle = {Proceedings of the 21st Annual IEEE Conference on Computational Complexity (CCC 2006)},
  pages     = {252--260},
  year      = {2006}
}

@inproceedings{CIP09,
  author    = {Chris Calabro and Russell Impagliazzo and Ramamohan Paturi},
  title     = {The Complexity of Satisfiability of Small Depth Circuits},
  booktitle = {Parameterized and Exact Computation (IWPEC 2009)},
  series    = {Lecture Notes in Computer Science},
  volume    = {5917},
  pages     = {75--85},
  publisher = {Springer},
  year      = {2009}
}

@inproceedings{CCX11,
  author    = {Ignacio Cascudo and Ronald Cramer and Chaoping Xing},
  title     = {The Torsion-Limit for Algebraic Function Fields and Its Application to Arithmetic Secret Sharing},
  booktitle = {Advances in Cryptology -- CRYPTO 2011},
  series    = {Lecture Notes in Computer Science},
  volume    = {6841},
  pages     = {685--705},
  publisher = {Springer},
  year      = {2011}
}

@inproceedings{ChenCramer06,
  author    = {Hao Chen and Ronald Cramer},
  title     = {Algebraic Geometric Secret Sharing Schemes and Secure Multi-Party Computations over Small Fields},
  booktitle = {Advances in Cryptology -- CRYPTO 2006},
  series    = {Lecture Notes in Computer Science},
  volume    = {4117},
  pages     = {521--536},
  publisher = {Springer},
  year      = {2006}
}

@article{CHKX06,
  author  = {Jianer Chen and Xiuzhen Huang and Iyad A. Kanj and Ge Xia},
  title   = {Strong Computational Lower Bounds via Parameterized Complexity},
  journal = {Journal of Computer and System Sciences},
  volume  = {72},
  number  = {8},
  pages   = {1346--1367},
  year    = {2006}
}

@misc{Claude26,
  author       = {{Claude (Anthropic)}},
  title        = {A $2^{o(n)}$ Time Algorithm for 3-{SAT}},
  howpublished = {Hexagon preprint hexagon:2610.00577v1},
  month        = oct,
  year         = {2026},
  note         = {\url{https://hexagonmath.org/2610.00577v1}}
}

@book{CFKLMPPS15,
  author    = {Marek Cygan and Fedor V. Fomin and {\L}ukasz Kowalik and Daniel Lokshtanov and D{\'a}niel Marx and Marcin Pilipczuk and Micha{\l} Pilipczuk and Saket Saurabh},
  title     = {Parameterized Algorithms},
  publisher = {Springer},
  year      = {2015}
}

@article{CDLMNOPSW16,
  author  = {Marek Cygan and Holger Dell and Daniel Lokshtanov and D{\'a}niel Marx and Jesper Nederlof and Yoshio Okamoto and Ramamohan Paturi and Saket Saurabh and Magnus Wahlstr{\"o}m},
  title   = {On Problems as Hard as {CNF-SAT}},
  journal = {ACM Transactions on Algorithms},
  volume  = {12},
  number  = {3},
  pages   = {41:1--41:24},
  year    = {2016}
}

@article{DellvanMelkebeek14,
  author  = {Holger Dell and Dieter van Melkebeek},
  title   = {Satisfiability Allows No Nontrivial Sparsification unless the Polynomial-Time Hierarchy Collapses},
  journal = {Journal of the ACM},
  volume  = {61},
  number  = {4},
  pages   = {23:1--23:27},
  year    = {2014}
}

@techreport{Dinur16,
  author      = {Irit Dinur},
  title       = {Mildly Exponential Reduction from Gap {3SAT} to Polynomial-Gap Label-Cover},
  institution = {Electronic Colloquium on Computational Complexity (ECCC)},
  number      = {TR16-128},
  year        = {2016}
}

@inproceedings{Drucker13,
  author    = {Andrew Drucker},
  title     = {Nondeterministic Direct Product Reductions and the Success Probability of {SAT} Solvers},
  booktitle = {Proceedings of the 54th Annual IEEE Symposium on Foundations of Computer Science (FOCS 2013)},
  pages     = {736--745},
  publisher = {IEEE Computer Society},
  year      = {2013},
  doi       = {10.1109/FOCS.2013.84}
}

@inproceedings{DNS16,
  author    = {Andrew Drucker and Jesper Nederlof and Rahul Santhanam},
  title     = {Exponential Time Paradigms Through the Polynomial Time Lens},
  booktitle = {24th Annual European Symposium on Algorithms (ESA 2016)},
  editor    = {Piotr Sankowski and Christos Zaroliagis},
  series    = {Leibniz International Proceedings in Informatics (LIPIcs)},
  volume    = {57},
  pages     = {36:1--36:14},
  publisher = {Schloss Dagstuhl -- Leibniz-Zentrum f{\"u}r Informatik},
  year      = {2016},
  doi       = {10.4230/LIPIcs.ESA.2016.36}
}

@inproceedings{FLN00,
  author    = {Uriel Feige and Michael Langberg and Kobbi Nissim},
  title     = {On the Hardness of Approximating {NP} Witnesses},
  booktitle = {Approximation Algorithms for Combinatorial Optimization (APPROX 2000)},
  pages     = {120--131},
  year      = {2000},
  doi       = {10.1007/3-540-44436-X_13}
}

@misc{Fischer26,
  author       = {Nick Fischer},
  title        = {The Hyperclique Hypothesis Is False},
  howpublished = {arXiv:2611.03880},
  year         = {2026},
  note         = {\url{https://arxiv.org/abs/2611.03880}}
}

@article{FortnowSanthanam11,
  author  = {Lance Fortnow and Rahul Santhanam},
  title   = {Infeasibility of Instance Compression and Succinct {PCP}s for {NP}},
  journal = {Journal of Computer and System Sciences},
  volume  = {77},
  number  = {1},
  pages   = {91--106},
  year    = {2011}
}

@inproceedings{GHLP99,
  author    = {Anna G{\'a}l and Shai Halevi and Richard J. Lipton and Erez Petrank},
  title     = {Computing from Partial Solutions},
  booktitle = {Proceedings of the 14th Annual IEEE Conference on Computational Complexity (CCC 1999)},
  pages     = {34--45},
  year      = {1999},
  doi       = {10.1109/CCC.1999.766260}
}

@book{GareyJohnson79,
  author    = {Michael R. Garey and David S. Johnson},
  title     = {Computers and Intractability: A Guide to the Theory of {NP}-Completeness},
  publisher = {W. H. Freeman},
  address   = {San Francisco},
  year      = {1979}
}

@article{GJS76,
  author  = {Michael R. Garey and David S. Johnson and Larry Stockmeyer},
  title   = {Some Simplified {NP}-Complete Graph Problems},
  journal = {Theoretical Computer Science},
  volume  = {1},
  number  = {3},
  pages   = {237--267},
  year    = {1976}
}

@article{GRW02,
  author  = {Andr{\'e} Gro{\ss}e and J{\"o}rg Rothe and Gerd Wechsung},
  title   = {Computing Complete Graph Isomorphisms and {H}amiltonian Cycles from Partial Ones},
  journal = {Theory of Computing Systems},
  volume  = {35},
  number  = {1},
  pages   = {81--93},
  year    = {2002},
  doi     = {10.1007/s00224-001-1048-9}
}

@article{HarnikNaor10,
  author  = {Danny Harnik and Moni Naor},
  title   = {On the Compressibility of {NP} Instances and Cryptographic Applications},
  journal = {SIAM Journal on Computing},
  volume  = {39},
  number  = {5},
  pages   = {1667--1713},
  year    = {2010}
}

@article{HeldKarp62,
  author  = {Michael Held and Richard M. Karp},
  title   = {A Dynamic Programming Approach to Sequencing Problems},
  journal = {Journal of the Society for Industrial and Applied Mathematics},
  volume  = {10},
  number  = {1},
  pages   = {196--210},
  year    = {1962},
  doi     = {10.1137/0110015}
}

@article{Hertli14,
  author  = {Timon Hertli},
  title   = {3-{SAT} Faster and Simpler -- {U}nique-{SAT} Bounds for {PPSZ} Hold in General},
  journal = {SIAM Journal on Computing},
  volume  = {43},
  number  = {2},
  pages   = {718--729},
  year    = {2014},
  doi     = {10.1137/120868177}
}

@article{IP01,
  author  = {Russell Impagliazzo and Ramamohan Paturi},
  title   = {On the Complexity of $k$-{SAT}},
  journal = {Journal of Computer and System Sciences},
  volume  = {62},
  number  = {2},
  pages   = {367--375},
  year    = {2001},
  doi     = {10.1006/jcss.2000.1727}
}

@article{IPZ01,
  author  = {Russell Impagliazzo and Ramamohan Paturi and Francis Zane},
  title   = {Which Problems Have Strongly Exponential Complexity?},
  journal = {Journal of Computer and System Sciences},
  volume  = {63},
  number  = {4},
  pages   = {512--530},
  year    = {2001},
  doi     = {10.1006/jcss.2001.1774}
}

@misc{IPW26,
  author       = {Russell Impagliazzo and Ramamohan Paturi and Ryan Williams},
  title        = {{ETH} Refutation: Examination and Discussion},
  howpublished = {Open letter to the theoretical computer science community, 26 October 2026},
  year         = {2026},
  note         = {\url{https://ethdiscussion.blog/2026/10/26/eth-refutation-examination-and-discussion/}}
}

@inproceedings{JansenPieterse15,
  author    = {Bart M. P. Jansen and Astrid Pieterse},
  title     = {Sparsification Upper and Lower Bounds for Graphs Problems and Not-All-Equal {SAT}},
  booktitle = {10th International Symposium on Parameterized and Exact Computation (IPEC 2015)},
  series    = {Leibniz International Proceedings in Informatics (LIPIcs)},
  volume    = {43},
  pages     = {163--174},
  publisher = {Schloss Dagstuhl -- Leibniz-Zentrum f{\"u}r Informatik},
  year      = {2015},
  doi       = {10.4230/LIPIcs.IPEC.2015.163}
}

@incollection{Karp72,
  author    = {Richard M. Karp},
  title     = {Reducibility among Combinatorial Problems},
  booktitle = {Complexity of Computer Computations},
  editor    = {Raymond E. Miller and James W. Thatcher and Jean D. Bohlinger},
  series    = {The IBM Research Symposia Series},
  pages     = {85--103},
  publisher = {Plenum Press},
  address   = {New York},
  year      = {1972},
  doi       = {10.1007/978-1-4684-2001-2_9}
}

@article{Karp82,
  author  = {Richard M. Karp},
  title   = {Dynamic Programming Meets the Principle of Inclusion and Exclusion},
  journal = {Operations Research Letters},
  volume  = {1},
  number  = {2},
  pages   = {49--51},
  year    = {1982}
}

@inproceedings{KumarSivakumar99,
  author    = {S. Ravi Kumar and D. Sivakumar},
  title     = {Proofs, Codes, and Polynomial-Time Reducibilities},
  booktitle = {Proceedings of the 14th Annual IEEE Conference on Computational Complexity (CCC 1999)},
  pages     = {46--53},
  year      = {1999}
}

@misc{KPSXZ26,
  author       = {Madhumita Kundu and Fahad Panolan and Saket Saurabh and Jie Xue and Meirav Zehavi},
  title        = {After {ETH}: Foundations of Subexponential Parameterized Algorithms},
  howpublished = {arXiv:2612.03668},
  year         = {2026},
  note         = {\url{https://arxiv.org/abs/2612.03668}}
}

@article{LMS11,
  author  = {Daniel Lokshtanov and D{\'a}niel Marx and Saket Saurabh},
  title   = {Lower Bounds Based on the Exponential Time Hypothesis},
  journal = {Bulletin of the EATCS},
  volume  = {105},
  pages   = {41--72},
  year    = {2011}
}

@article{LMS18,
  author  = {Daniel Lokshtanov and D{\'a}niel Marx and Saket Saurabh},
  title   = {Slightly Superexponential Parameterized Problems},
  journal = {SIAM Journal on Computing},
  volume  = {47},
  number  = {3},
  pages   = {675--702},
  year    = {2018}
}

@inproceedings{ManurangsiRaghavendra17,
  author    = {Pasin Manurangsi and Prasad Raghavendra},
  title     = {A Birthday Repetition Theorem and Complexity of Approximating Dense {CSP}s},
  booktitle = {44th International Colloquium on Automata, Languages, and Programming (ICALP 2017)},
  series    = {Leibniz International Proceedings in Informatics (LIPIcs)},
  year      = {2017}
}

@techreport{MazorPass26,
  author      = {Noam Mazor and Rafael Pass},
  title       = {Counting from Geographic Information Retrieval: An Elementary Refutation of {ETH}},
  institution = {Electronic Colloquium on Computational Complexity (ECCC)},
  number      = {TR26-347},
  year        = {2026},
  note        = {\url{https://eccc.weizmann.ac.il/report/2026/347/}}
}

@misc{MITHardness26,
  author       = {{MIT Hardness Group} and Josh Brunner and Erik D. Demaine and Fabian Frei and Timothy Gomez and Markus Hecher and Jeffery Li and Jayson Lynch},
  title        = {{ETH} Is Dead, Long Live {SH}},
  howpublished = {arXiv:2611.02650},
  year         = {2026},
  note         = {\url{https://arxiv.org/abs/2611.02650}}
}

@article{MonienSpeckenmeyer85,
  author  = {Burkhard Monien and Ewald Speckenmeyer},
  title   = {Solving Satisfiability in Less than $2^n$ Steps},
  journal = {Discrete Applied Mathematics},
  volume  = {10},
  number  = {3},
  pages   = {287--295},
  year    = {1985}
}

@misc{Nederlof16notes,
  author       = {Jesper Nederlof},
  title        = {Lecture Notes on {OPP} Algorithms},
  howpublished = {Preliminary draft, Utrecht University},
  month        = jun,
  year         = {2016},
  note         = {\url{https://webspace.science.uu.nl/~neder003/OPP.pdf}}
}

@misc{OpenAI26,
  author       = {{OpenAI}},
  title        = {The Exponential Time Hypothesis Is False},
  howpublished = {OpenAI Math Release preprint, dated 17 October 2026, revised 25 October 2026},
  year         = {2026},
  note         = {\url{https://github.com/openai/math/tree/main/preprints}}
}

@misc{Paturi15slides,
  author       = {Ramamohan Paturi},
  title        = {{(S)ETH} and a Survey of Consequences},
  howpublished = {Lecture slides, Simons Institute for the Theory of Computing},
  month        = aug,
  year         = {2015},
  note         = {\url{https://simons.berkeley.edu/sites/default/files/docs/3674/simons2015eth.pdf}}
}

@inproceedings{PaturiPudlak10,
  author    = {Ramamohan Paturi and Pavel Pudl{\'a}k},
  title     = {On the Complexity of Circuit Satisfiability},
  booktitle = {Proceedings of the 42nd ACM Symposium on Theory of Computing (STOC 2010)},
  editor    = {Leonard J. Schulman},
  pages     = {241--250},
  publisher = {ACM},
  year      = {2010},
  doi       = {10.1145/1806689.1806724}
}

@article{PPZ99,
  author  = {Ramamohan Paturi and Pavel Pudl{\'a}k and Francis Zane},
  title   = {Satisfiability Coding Lemma},
  journal = {Chicago Journal of Theoretical Computer Science},
  year    = {1999},
  note    = {Preliminary version in FOCS 1997}
}

@article{PPSZ05,
  author  = {Ramamohan Paturi and Pavel Pudl{\'a}k and Michael E. Saks and Francis Zane},
  title   = {An Improved Exponential-Time Algorithm for $k$-{SAT}},
  journal = {Journal of the ACM},
  volume  = {52},
  number  = {3},
  pages   = {337--364},
  year    = {2005},
  doi     = {10.1145/1066100.1066101}
}

@inproceedings{PST17,
  author    = {Pavel Pudl{\'a}k and Dominik Scheder and Navid Talebanfard},
  title     = {Tighter Hard Instances for {PPSZ}},
  booktitle = {44th International Colloquium on Automata, Languages, and Programming (ICALP 2017)},
  series    = {Leibniz International Proceedings in Informatics (LIPIcs)},
  volume    = {80},
  pages     = {85:1--85:13},
  publisher = {Schloss Dagstuhl -- Leibniz-Zentrum f{\"u}r Informatik},
  year      = {2017}
}

@article{Scheder24,
  author  = {Dominik Scheder},
  title   = {{PPSZ} Is Better than You Think},
  journal = {TheoretiCS},
  volume  = {3},
  year    = {2024},
  note    = {Preliminary version in FOCS 2021}
}

@inproceedings{SchederTalebanfard20,
  author    = {Dominik Scheder and Navid Talebanfard},
  title     = {Super Strong {ETH} Is True for {PPSZ} with Small Resolution Width},
  booktitle = {35th Computational Complexity Conference (CCC 2020)},
  series    = {Leibniz International Proceedings in Informatics (LIPIcs)},
  volume    = {169},
  pages     = {3:1--3:12},
  publisher = {Schloss Dagstuhl -- Leibniz-Zentrum f{\"u}r Informatik},
  year      = {2020}
}

@inproceedings{Schoning99,
  author    = {Uwe Sch{\"o}ning},
  title     = {A Probabilistic Algorithm for $k$-{SAT} and Constraint Satisfaction Problems},
  booktitle = {Proceedings of the 40th Annual Symposium on Foundations of Computer Science (FOCS 1999)},
  pages     = {410--414},
  publisher = {IEEE Computer Society},
  year      = {1999},
  doi       = {10.1109/SFFCS.1999.814612}
}

@article{StearnsHunt90,
  author  = {Richard E. Stearns and Hunt, III, Harry B.},
  title   = {Power Indices and Easier Hard Problems},
  journal = {Mathematical Systems Theory},
  volume  = {23},
  pages   = {209--225},
  year    = {1990},
  doi     = {10.1007/BF02090776}
}

@inproceedings{SV19,
  author    = {Noah Stephens{-}Davidowitz and Vinod Vaikuntanathan},
  title     = {{SETH}-Hardness of Coding Problems},
  booktitle = {60th IEEE Annual Symposium on Foundations of Computer Science (FOCS 2019)},
  year      = {2019},
  doi       = {10.1109/FOCS.2019.00027}
}

@misc{Szeider26clique,
  author       = {Stefan Szeider},
  title        = {After {ETH}: The $k\times k$ {C}lique Hypothesis},
  howpublished = {Technical note, Zenodo, version 3},
  year         = {2026},
  note         = {Version 1: \url{https://doi.org/10.5281/zenodo.23797197}}
}

@article{Tovey84,
  author  = {Craig A. Tovey},
  title   = {A Simplified {NP}-Complete Satisfiability Problem},
  journal = {Discrete Applied Mathematics},
  volume  = {8},
  number  = {1},
  pages   = {85--89},
  year    = {1984},
  doi     = {10.1016/0166-218X(84)90081-7}
}

@inproceedings{Vassilevska18,
  author    = {Vassilevska Williams, Virginia},
  title     = {On Some Fine-Grained Questions in Algorithms and Complexity},
  booktitle = {Proceedings of the International Congress of Mathematicians (ICM 2018)},
  volume    = {3},
  pages     = {3447--3487},
  publisher = {World Scientific},
  year      = {2018}
}

@misc{VassilevskaZamir26,
  author       = {Vassilevska Williams, Virginia and Or Zamir},
  title        = {The $k$-{C}lique Hypothesis Is Dead, for Good},
  howpublished = {arXiv:2611.09764},
  year         = {2026},
  note         = {\url{https://arxiv.org/abs/2611.09764}}
}

@article{Williams05,
  author  = {Ryan Williams},
  title   = {A New Algorithm for Optimal 2-Constraint Satisfaction and Its Implications},
  journal = {Theoretical Computer Science},
  volume  = {348},
  number  = {2--3},
  pages   = {357--365},
  year    = {2005}
}

@misc{KKM26,
  author       = {Pritish Kamath and Ravi Kumar and Pasin Manurangsi},
  title        = {Differential Privacy Meets Fixed Parameter Tractability: Algorithms and Lower Bounds},
  howpublished = {arXiv:2609.12508v2},
  month        = dec,
  year         = {2026},
  note         = {\url{https://arxiv.org/abs/2609.12508v2}}
}

@misc{ELSX26a,
  author       = {{E S}, Ajaykrishnan and Daniel Lokshtanov and Saket Saurabh and Jie Xue},
  title        = {After {ETH}: Directed {H}amiltonicity in Subexponential Time},
  howpublished = {arXiv:2612.06420},
  year         = {2026},
  note         = {\url{https://arxiv.org/abs/2612.06420}}
}

@misc{KKN26,
  author       = {Tomohiro Koana and Soh Kumabe and Jesper Nederlof},
  title        = {Subexponential-Time Algorithms for $k$-{S}et {C}over and {H}amiltonicity via Containers},
  howpublished = {arXiv:2612.05927},
  year         = {2026},
  note         = {\url{https://arxiv.org/abs/2612.05927}}
}

@misc{ELSX26b,
  author       = {{E S}, Ajaykrishnan and Daniel Lokshtanov and Saket Saurabh and Jie Xue},
  title        = {After {ETH}: Subexponential Parameterized Algorithms for Undirected Paths and Cycles},
  howpublished = {arXiv:2612.13406},
  year         = {2026},
  note         = {\url{https://arxiv.org/abs/2612.13406}}
}

@misc{Manurangsi26,
  author       = {Pasin Manurangsi},
  title        = {Almost-Polynomial Ratio {A}lmost-{ETH}-Hardness of Approximating Densest $k$-Subgraph},
  howpublished = {arXiv:1611.05991v3},
  month        = oct,
  year         = {2026},
  note         = {\url{https://arxiv.org/abs/1611.05991v3}}
}

@misc{AlmanVassilevska26,
  author       = {Josh Alman and Vassilevska Williams, Virginia},
  title        = {Truly Subquadratic {3SUM} and Truly Subcubic {APSP} via Triangles in Sparse Lopsided Graphs},
  howpublished = {arXiv:2610.06783},
  year         = {2026},
  note         = {\url{https://arxiv.org/abs/2610.06783}}
}

@book{DGH26,
  author    = {Erik D. Demaine and William Gasarch and MohammadTaghi Hajiaghayi},
  title     = {Computational Intractability: A Guide to Algorithmic Lower Bounds},
  publisher = {MIT Press},
  year      = {2026}
}

@article{HopcroftKarp73,
  author  = {John E. Hopcroft and Richard M. Karp},
  title   = {An $n^{5/2}$ Algorithm for Maximum Matchings in Bipartite Graphs},
  journal = {SIAM Journal on Computing},
  volume  = {2},
  number  = {4},
  pages   = {225--231},
  year    = {1973}
}

@inproceedings{HLR07,
  author    = {Chun-Yuan Hsiao and Chi-Jen Lu and Leonid Reyzin},
  title     = {Conditional Computational Entropy, or Toward Separating Pseudoentropy from Compressibility},
  booktitle = {Advances in Cryptology -- EUROCRYPT 2007},
  series    = {Lecture Notes in Computer Science},
  volume    = {4515},
  pages     = {169--186},
  publisher = {Springer},
  year      = {2007}
}

@article{Cai90,
  author  = {Jin-Yi Cai},
  title   = {Lower Bounds for Constant-Depth Circuits in the Presence of Help Bits},
  journal = {Information Processing Letters},
  volume  = {36},
  number  = {2},
  pages   = {79--83},
  year    = {1990}
}

@article{NRS99,
  author  = {Noam Nisan and Steven Rudich and Michael Saks},
  title   = {Products and Help Bits in Decision Trees},
  journal = {SIAM Journal on Computing},
  volume  = {28},
  number  = {3},
  pages   = {1035--1050},
  year    = {1999}
}

@article{Yap83,
  author  = {Chee-Keng Yap},
  title   = {Some Consequences of Non-Uniform Conditions on Uniform Classes},
  journal = {Theoretical Computer Science},
  volume  = {26},
  number  = {3},
  pages   = {287--300},
  year    = {1983}
}

@article{GarciaStichtenoth95,
  author  = {Arnaldo Garcia and Henning Stichtenoth},
  title   = {A Tower of {A}rtin--{S}chreier Extensions of Function Fields Attaining the {D}rinfeld--{V}l{\u{a}}du{\c{t}} Bound},
  journal = {Inventiones Mathematicae},
  volume  = {121},
  number  = {1},
  pages   = {211--222},
  year    = {1995}
}

@book{Goldreich08,
  author    = {Oded Goldreich},
  title     = {Computational Complexity: A Conceptual Perspective},
  publisher = {Cambridge University Press},
  year      = {2008}
}
}

\appendix

\section{Proofs for Section~\ref{sec:prelims}}\label{app:sec2}

\subsection{Compressed witnesses}\label{app:compression}

\begin{proof}[Proof of Proposition~\ref{prop:compression}]
For (ii), the algorithm samples the seed $r$ and a uniformly
random string $u\in\{0,1\}^k$. With probability at least $\gamma$ the seed is
such that some string is accepted, and with probability $2^{-k}$ our $u$ is
that string.

For (i), let $A$ be an OPP algorithm that succeeds with probability at least
$2^{-k}$ on the yes-instance $x$, and pad its random tape to $D=\poly(L)$
bits. As the public seed we take a uniformly random affine map
$\Phi\colon\F_2^k\to\F_2^D$. Given a string $u\in\{0,1\}^k$, the decoder runs
$A$ on the random tape $\Phi(u)$, and the verifier accepts $u$ if the output
is a witness. By construction, every accepted string is decoded to a witness,
and the decoder evaluates $A$ on a single random tape. We need to show that
some string is accepted with probability at least $1/2$. Fix a yes-instance,
and let $X$ be the number of strings $u$ for which $A$ succeeds on the tape
$\Phi(u)$. The tapes $\Phi(u)$ are uniformly distributed and pairwise
independent. Therefore $\mu=\E[X]\ge 1$ and $\E[X^2]\le\mu^2+\mu$, and the
Cauchy--Schwarz inequality gives
$\Pr[X>0]\ge\mu^2/\E[X^2]\ge\mu/(\mu+1)\ge 1/2$.
\end{proof}

Constant factors in the success probability play no role in what follows:
if an OPP algorithm succeeds with probability $p\le 1/4$, then three
independent runs succeed with probability at least $2p$. In particular, the
choice of $1/2$ for the completeness is not important.

We now show that LWH holds if and only if $\HSAT(c)$ holds for some $c>0$.
First assume $\HSAT(c)$, and suppose that all sufficiently large satisfiable
formulas have a compression to $k(n)\le cn-1$ bits with completeness $1/2$.
Proposition~\ref{prop:compression}(ii) turns it into an OPP algorithm that
succeeds on all these formulas with probability at least
$\frac12 2^{-k(n)}\ge 2^{-cn}$, which is impossible. So there are no
compressed witnesses of length $cn-1$, and LWH holds with any constant smaller
than $c$. Conversely, assume that there are no compressed witnesses of length
$cn$, let $0<c'<c$, and suppose that $\HSAT(c')$ fails. Choose a rational
number $c''$ with $c'<c''<c$. For all sufficiently large $n$ we have
$\floor{c''n}\ge c'n$, and so the exponent $\floor{c''n}$ is attainable. By
Proposition~\ref{prop:compression}(i) there is then a compression to
$\floor{c''n}\le cn$ bits, a contradiction. For Hamiltonian graphs and
$\HHP$ the argument is the same.

\subsection{Changing the parameter in Drucker's theorem}\label{app:drucker}

\begin{proof}[Proof of Proposition~\ref{prop:drucker}]
Let $F$ be a 3-CNF of description length $L$ with $m$ clauses. If one of the
clauses is empty then $F$ is not satisfiable, so assume that none is. We split the occurrences of the literals as in the work of
Tovey~\cite{Tovey84}. Every occurrence of a literal gets a new variable of its
own, and the occurrence keeps its sign. For every original variable with
$s\ge 2$ occurrences we arrange its $s$ copies in a directed cycle, and add
the $s$ implications from each copy to the next one. These implications force
all the copies to be equal. A copy occurs once in an original clause and in at
most two implications. So the new formula has $N\le 3m=O(L)$ variables, each
occurring at most three times, and its clauses have width at most three. If $F$ is satisfiable then so is the new
formula. And from a satisfying assignment of the new formula we get a
satisfying assignment of $F$: read one copy of every variable, and set the
variables of $F$ that do not occur to zero.

Now suppose that some OPP algorithm finds a satisfying assignment with probability at
least $2^{-CN^{1-\eps}}$ on all sufficiently large formulas of the class in
the statement. For all sufficiently large $L$ we have
$CN^{1-\eps}\le L^{1-\eps/2}$. Hence, if we compose the splitting with this algorithm (and solve the finitely many small formulas by exhaustive search), we
contradict Drucker's theorem with $\gamma=1-\eps/2$.
\end{proof}

\section{Proofs for Section~\ref{sec:lwh}}\label{app:sec3}

\subsection{Sampling a branch of the sparsification tree}\label{app:leaf}

The branches of the sparsification lemma are given as the leaves of a tree,
and we do not know how many leaves lie below each vertex. Walking down from
the root and following each edge with probability $1/2$ can therefore be far
from uniform. Instead we use an encoding of the leaves that can be ranked.

\begin{lemma}\label{lem:leaf}
Consider a binary tree of depth at most $d$ in which every path from the root
contains at most $r$ right edges, and suppose that the children of a vertex
can be computed in polynomial time. Then one can sample a leaf in polynomial
time, using a bounded number of fair coins, so that every leaf is obtained
with probability at least $\frac12\bigl(\sum_{j\le r}\binom{d}{j}\bigr)^{-1}$.
\end{lemma}

\begin{proof}
The code of a leaf is the sequence of left and right edges on the path from
the root to it, padded with zeroes (that is, left edges) to length $d$. No
such path is a prefix of another, so different leaves get different codes.
Moreover, every code lies in the Hamming ball of radius $r$ in $\{0,1\}^d$.
This ball has $V=\sum_{j\le r}\binom{d}{j}$ elements, and they can be counted
and unranked in polynomial time. So we draw $\ceil{\log_2 V}$ fair bits, fail
if their value is at least $V$, unrank the corresponding string, and follow
the path that it describes from the root until we reach a leaf.
\end{proof}

\begin{proof}[Proof of Lemma~\ref{lem:sparsify}]
We rely on the analysis of the sparsification lemma of Impagliazzo, Paturi,
and Zane~\cite{IPZ01}, in the form that it takes in the thesis of
Calabro~\cite[Lemmas~5.11--5.13 and Theorems~5.15 and~5.17]{Calabro09}. Recall
that the sparsification algorithm is a binary branching process. At every step
it finds, in polynomial time, a collection of clauses that share a common part
(the ``heart''). It then branches into two formulas: in one of them the heart
is added as a clause, and in the other the remaining parts of these clauses
(the ``petals'') are added. The leaves of the tree obtained in this way are
sparse formulas on the same variables. The set of solutions of each leaf is
contained in the set of solutions of $F$, and the disjunction of the leaves is
equivalent to $F$. What we need from the analysis is the following. For a suitable choice of
the parameters, the depth of the tree is at most
$d=O(n)$~\cite[Lemma~5.11]{Calabro09}, every path from the root contains at
most $r$ edges of the second type~\cite[Lemma~5.12]{Calabro09}, and
$\sum_{j\le r}\binom{d}{j}\le 2^{\eps'n}$ for any prescribed $\eps'>0$,
where the density $D$ of the leaves depends on $\eps'$. The last bound is
how the number of leaves is estimated in the proof
of~\cite[Lemma~5.13]{Calabro09}.

We choose $\eps'<\eps$ and sample a leaf by means of Lemma~\ref{lem:leaf}. For
all sufficiently large $n$, every leaf is obtained with probability at least
$\frac12 2^{-\eps'n}\ge 2^{-\eps n}$. If $F$ is satisfiable, then at least one
of the leaves is satisfiable. The leaves are never enumerated.
\end{proof}

\subsection{Classical reductions of linear size}\label{app:classical}

We give the details behind Corollary~\ref{cor:classical}. In all the
reductions below the input is a $D$-sparse formula with $n$ variables and
$m=O(n)$ clauses, for a fixed $D$. We first remove tautological clauses and
repeated literals, and check whether the formula contains an empty clause. All
the constructions are deterministic and witness-preserving, and they satisfy
$K=O(n)$, so that Theorem~\ref{thm:transfer} applies.

\emph{Independent Set and Vertex Cover.} There is a vertex for every
occurrence of a literal. The occurrences in the same clause form a clique, and
any two complementary occurrences are joined by an edge. An independent set of
size $m$ contains exactly one literal from every clause, and these literals
are consistent with each other; conversely, every satisfying assignment gives
such an independent set. The graph has at most $3m$ vertices. For Vertex Cover we take the complement of the
independent set.

\emph{3-Coloring.} If a clause has fewer than three literals, we pad it by
repeating a literal. Let $s$ be a new variable that is shared by all the
clauses, and for every clause let $z$ be a new variable. The clause
$a\vee b\vee c$ is replaced by $\NAE(a,b,z)\wedge\NAE(\neg z,c,s)$. Some value
of $z$ satisfies these two constraints if and only if $a,b,c,s$ are not all
equal. We may assume that $s=0$, complementing all the variables if necessary,
and then we have an assignment that satisfies the original clauses. The graph
is the following one~\cite{GJS76}. There is a triangle on the vertices
$T,F,B$. For every variable $x$ there are two adjacent vertices $x$ and
$\neg x$, both adjacent to $B$, which forces them to receive the two different
truth colors. For every NAE constraint we add a triangle, and we join each of
its three vertices to one of the three literal vertices of the constraint.
Such a triangle can be colored if and only if the three literals are not all
equal. The graph has $O(n+m)$ vertices, and a satisfying assignment can be
read off from any proper 3-coloring.

\emph{Subset Sum.} We use the standard reduction~\cite{GareyJohnson79}, with
numbers in base ten that have $n+m$ digits, one for every variable and one for
every clause. Every variable has two numbers, one for each truth value. Each
of the two has the digit one in the position of the variable, and in the
positions of the clauses that are satisfied by the corresponding literal.
Every clause has two slack numbers, with the digits one and two, respectively,
in the position of the clause. The target has the digit one in the position of
every variable and the digit four in the position of every clause. There are
never any carries, a solution must contain exactly one of the two numbers of
every variable, and a clause with $t$ true literals can reach the digit four
if and only if $1\le t\le 3$. So the solutions correspond to the satisfying
assignments. There are $2n+2m$ items, and each has $O(n+m)$ bits.

\section{Proof of Theorem~\ref{thm:ncp}}\label{app:sec4}

The main tool is a construction that turns a verifier into a code. The
verifier is Boolean, and we denote its witness bits by $x$. The verifier is given by a system of
equations
\[
  (Uu)\star(Vu)=Wu,\qquad u=(1,x,w),
\]
over $\F_2$, where $\star$ denotes coordinatewise multiplication, $w$ consists
of auxiliary bits, and $U,V,W$ are fixed binary matrices.
We require that an accepting $x$
has exactly one extension $w$ that satisfies the system, that this extension
can be computed in polynomial time from $x$, and that a rejected $x$ has
no such extension. Every Boolean circuit can be written in this form. One
takes an auxiliary bit for every gate, one equation for every AND gate, an
equation $1\cdot\ell(u)=0$ for every affine relation $\ell(u)=0$ (the
definition of a XOR or NOT gate, for example), and one more equation that sets
the output bit to one.

\begin{theorem}[Compiling a verifier into a code]\label{thm:compiler}
Let $s$ be the number of equations plus the number of bits of $(x,w)$, plus
one. There are absolute constants $a,b,\eta>0$ and a deterministic
polynomial-time construction of an injective linear map
$G\colon\F_2^K\to\F_2^L$, a vector $y\in\F_2^L$, and an integer $R$, where
$K,L,R=\Theta(s)$ and $K\ge aL$, such that the following holds. The code
$\im G$ has minimum distance at least $bL$. There is a bijection, computable in
polynomial time in both directions, between the accepting witnesses and the
codewords at distance exactly $R$ from $y$, and every other codeword is at
distance at least $R+\eta L$ from $y$.
\end{theorem}

\begin{proof}[Proof of Theorem~\ref{thm:compiler}]
Pad the system with trivial equations until
its number $k$ of rows equals $s$, and regard its bits as elements of the
field $Q=\F_{16}$. We use the multiplicative test of Bitansky, Harsha, Ishai,
Rothblum, and Wu~\cite{BHIRW26} (see Theorems~3.6 and~4.5 of the full
version). Their Theorem~3.6, which is based on algebraic geometry
codes (see also~\cite{GarciaStichtenoth95,ChenCramer06,CCX11}),
provides a polynomial-time constructible $Q$-linear code of length
$\ell=O(k)$ and dimension at least $k$ whose \emph{square} has relative
distance at least an absolute constant $\delta>0$. Here, the square of a code
is the span of the coordinatewise products of pairs of its codewords. We take
a $k$-dimensional subcode, and put its encoder $E\colon Q^k\to Q^{\ell}$ in
systematic form. Look at the first $k$ coordinates. There, the squares of the
rows of the systematic generator matrix are the $k$ unit vectors. So these
coordinates can be extended to an information set of the square of the
subcode, and with this information set we choose a systematic encoder
$E_*\colon Q^{k_*}\to Q^{\ell}$ for the square that has the same first $k$
coordinates as $E$. All of this is Gaussian elimination, and
$k\le k_*\le\ell$.

Next we define the messages and the test. For every proposed evaluation $u$
there is a unique $\pi_u\in Q^{k_*}$ with
\[
  E_*(\pi_u)=E(Uu)\star E(Vu),
\]
because the right-hand side belongs to the square. The vector $\pi_u$ can be
computed from $u$, and its first $k$ coordinates are equal to
$(Uu)\star(Vu)$. A message is $z=(x,w,\pi)$, where every symbol of
$\pi\in Q^{k_*}$ is written with four bits, using a fixed basis of $Q$ over
$\F_2$. In particular, the length $K$ of a message is $\Theta(k)$. For each
$i\in\{1,\ldots,\ell\}$ we form the tuple
\[
  t_i(z)=\bigl(E(Uu)_i,\;E(Vu)_i,\;E_*(\pi)_i,\;
  E_*\bigl((Wu-\pi_{[k]})\,\|\,0^{k_*-k}\bigr)_i\bigr),
\]
whose sixteen bits are affine functions of $z$. Let
$T=\{(v,v',vv',0):v,v'\in Q\}$. If the evaluation is accepting and
$\pi=\pi_u$, then $t_i\in T$ for every $i$; we call such a message canonical. If
$\pi\neq\pi_u$, then by the distance of the square, the third entry disagrees
with the product of the first two on at least $\delta\ell$ coordinates. If
$\pi=\pi_u$ and some equation fails, then the fourth entry is nonzero on at
least $\delta\ell$ coordinates. These two cases cover all the messages other
than the canonical ones. In particular, they cover an incorrect $\pi$ that is
attached to an accepting witness, and an incorrect $w$.

We now turn the test into linear equations. For each $i$, each $r\in T$, and
each $h\in\F_2^{16}$, we include the equation
\[
  \langle h,t_i(z)\rangle=\langle h,r\rangle
\]
over $\F_2$. If $t_i=r$ then all $h$ pass, and otherwise exactly half of them
pass. Consequently, among the $J=\ell\abs{T}2^{16}$ equations, the fraction of
satisfied ones is
\[
  \tfrac12+\tau\,\abs{\{i:t_i(z)\in T\}}/\ell,\qquad\tau=1/(2\abs{T}).
\]
We move every constant to the right-hand side, so that the left-hand sides
are linear forms in $z$.

The map that we have so far need not be injective, and its image need not have
constant relative distance. To take care of both, we choose a fixed injective
linear encoder $\Gamma\colon\F_2^K\to\F_2^M$ with $M=\Theta(K)$ and relative
distance $d_0>0$. The same family of codes supplies one: pack the bits into
symbols of $Q$, pad with zeroes, encode by a systematic subcode, and expand
every symbol to four bits. A nonzero codeword of the code over $Q$ has weight
at least $\delta$ times the length, since its coordinatewise square has the
same support and belongs to the square of the code. Hence one can take
$d_0=\delta/4$. For every $j\in\{1,\ldots,M\}$ we append both equations
$(\Gamma z)_j=0$ and $(\Gamma z)_j=1$. For every message, these two equations
together contribute exactly one violated equation per coordinate. Let $G$ be
the matrix of all the left-hand sides, and let $y$ be the vector of the
right-hand sides. Then
\[
  L=J+2M,\qquad R=(\tfrac12-\tau)J+M,
\]
every canonical accepting message is at distance exactly $R$ from $y$, and
every other message is at distance at least $R+\tau\delta J$. All of
$k,K,M,J,L,R$ are within absolute constant factors of one another, and the
minimum distance of $\im G$ is at least $2d_0M$. This gives the constants
$a,b,\eta$. Finally, the bijection is computed as follows. To encode a
witness, we compute the gate values and $\pi_u$, and apply $G$. Given a
codeword at distance $R$, we invert $G$ by Gaussian elimination and read off
$x$.
\end{proof}

\begin{proof}[Proof of Theorem~\ref{thm:ncp}]
Assume $\HSAT(\cS)$. By Theorem~\ref{thm:sparse} there are constants $D$ and
$\alpha>0$ such that finding a satisfying assignment of a $D$-sparse 3-CNF on
$n$ variables is $\alpha n$-unpredictable. Let $F$ be such a formula. To
verify that an assignment $x$ satisfies $F$, we evaluate $F$ by a circuit with
$O(n)$ gates and require its output to be one. The gate values are determined
by $x$, and hence every satisfying assignment has exactly one extension to the
auxiliary bits. The number of equations and the number of private bits are
both $O(n)$. We apply Theorem~\ref{thm:compiler} to this verifier. The result is a code of length $N\le An$, where the constant $A$
depends only on $D$, with dimension at least $aN$ and minimum distance at
least $bN$, together with a target $y$ and an integer $R$. The codewords at
distance exactly $R$ from $y$ are in bijection with the satisfying assignments
of $F$, and every other codeword is at distance at least $R+\eta N$ from $y$.

Suppose that $F$ is satisfiable. Then $R$ is the distance from $y$ to the
code. Let $\gamma=1+\eta/2$. Since $R\le N$, we have $\gamma R<R+\eta N$, and
so every codeword at distance at most $\gamma R$ from $y$ is at distance
exactly $R$. From such a codeword we compute a satisfying assignment of $F$ by
means of the bijection. This is a deterministic witness-preserving reduction
with $N\le An$. Suppose now that some polynomial-time algorithm has success
probability $2^{-cN}$ for some $c<\alpha/A$. Then Lemma~\ref{lem:onecall}
gives an OPP algorithm that finds a satisfying assignment of $F$ with
probability at least $2^{-cAn}>2^{-\alpha n}$ for all sufficiently large $n$,
a contradiction.
\end{proof}

\section{Proof of Proposition~\ref{prop:hpbounds}}\label{app:hpbounds}

\begin{proof}[Proof of Proposition~\ref{prop:hpbounds}]
(i) Let $a=\ceil{n/2}$ and $b=\floor{n/2}$. We guess an ordered list
$(v_1,\ldots,v_a)$ of distinct vertices, which we hope are the vertices at the
positions $1,3,\ldots,2a-1$ of the path. There are $P=n!/b!$ such lists. To
sample one, we draw $\ceil{\log_2 P}$ fair bits, fail if their value is at
least $P$, and otherwise output the list with this rank; thus every list is
chosen with probability at least $1/(2P)$. Given the list, we construct a
bipartite graph. One side consists of the $b$ vertices that were not guessed.
The other side consists of the slots between consecutive guessed vertices,
and, if $n$ is even, one more slot after $v_a$. A vertex $u$ is adjacent to
the slot between $v_i$ and $v_{i+1}$ if both $v_iu$ and $uv_{i+1}$ are edges
of the input graph, and it is adjacent to the last slot if $v_au$ is an edge.
(In the directed case, read ``arcs'' for ``edges''.) A perfect matching in
this bipartite graph can be found in polynomial time, and it gives a
Hamiltonian path. For the analysis, fix any Hamiltonian path. If the guessed
list is the list of the vertices at its odd positions, then a perfect matching
exists. The success probability is therefore at least $b!/(2\,n!)$. By
Stirling's formula this is
$2^{-\frac12 n\log_2 n+\frac12(\log_2 e-1)n-O(\log n)}$, and $\log_2 e>1$.

(ii), (iii) The same deterministic reduction is used for both statements. Let
$F$ be a satisfiable formula with $q$ variables and $m=O(q)$ nonempty clauses
of width at most three. This covers $D$-sparse formulas for a fixed $D$, and
also the formulas of Proposition~\ref{prop:drucker}, which have at most $3q$
clauses because every variable occurs at most three times. We fill every clause to three slots by
repeating a literal, and form the usual instance of Vertex
Cover~\cite{GareyJohnson79}: every variable gives an edge between its two
literal vertices, every clause gives a triangle on its three slots, and every
slot is joined to the vertex of its literal. This graph has $2q+3m$ vertices
and $q+6m$ edges. A vertex cover of size at most $k=q+2m$ must contain exactly
one literal of every variable and exactly two slots of every clause, and the
literal of the omitted slot must be in the cover. So if we set the chosen
literals to true, the formula is satisfied. Conversely, a satisfying
assignment gives a cover of this size: omit one true slot of every clause.

Next comes the reduction of Garey and Johnson from Vertex Cover to undirected
Hamiltonian Cycle~\cite[Theorem~3.4]{GareyJohnson79}. It uses $k$ selector
vertices, and a component with twelve vertices for every edge. A cover can be
read off from a Hamiltonian cycle as follows. The parts of the cycle between
consecutive selectors follow the chains of $k$ distinct vertices of the
original graph, and every edge component is traversed along the chain of at
least one of its endpoints. The selected chains thus give a vertex cover of
size $k$, and we compute it by tracing the cycle. The last step turns the
cycle into a path. We replace one vertex of the graph by two copies with the
same neighbors, and attach a new leaf to each copy. A Hamiltonian path of the
new graph connects the two leaves, and if we delete the leaves and identify
the copies we get a Hamiltonian cycle of the old graph; conversely, every
Hamiltonian cycle gives such a path. The number of vertices of the output is
$N=k+12(q+6m)+3$, and so $N\le Aq$ for a constant $A$.

For (iii) we apply the reduction to the formulas of
Proposition~\ref{prop:drucker}. An OPP algorithm with success probability
$2^{-N^{1-\eps}}$ would succeed with probability at least
$2^{-A^{1-\eps}q^{1-\eps}}$ on all sufficiently large formulas of this
class, contradicting the proposition. For (ii), assume $\HSAT(\cS)$. By
Theorem~\ref{thm:sparse} there are constants $D$ and $\alpha>0$ such that
$D$-sparse formulas are $\alpha q$-unpredictable. We apply the reduction to
these formulas and let $0<d<\alpha/A$, where $A$ is the constant that
corresponds to this $D$. An OPP algorithm with success probability $2^{-dN}$
would succeed on them with probability more than $2^{-\alpha q}$.
\end{proof}

\end{document}